\documentclass[aps,prb,reprint,longbibliography,amsmath,amssymb]{revtex4-2}
\usepackage[T1]{fontenc}
\usepackage[utf8]{inputenc}
\usepackage{lmodern}
\usepackage{graphicx,bm,booktabs,xcolor}
\usepackage{microtype}
\usepackage[colorlinks=true,citecolor=blue,linkcolor=blue,urlcolor=blue]{hyperref}
\hypersetup{pdftitle={Topology suppresses but does not destroy quantum magic},pdfauthor={Antonio M. Garcia-Garcia}}
\graphicspath{{figures/}}

\newcommand{\AF}{\mathcal{A}}
\newcommand{\Tr}{\operatorname{Tr}}
\newcommand{\sgn}{\operatorname{sgn}}

\newcommand{\norm}[1]{\left\lVert#1\right\rVert}

\newcounter{amgg}
\newcommand\amg[1]{\protect\stepcounter{amgg}{\color{red} [AMG\arabic{amgg}: #1]}}
\newif\ifreviewnotes
\reviewnotestrue
\newcommand{\reviewnote}[2]{\ifreviewnotes\unskip\ {\color{blue}\textbf{[Review #1:} #2]}\fi}
\definecolor{novrevisiongreen}{RGB}{0,91,61}

\newif\ifansweredAMG
\answeredAMGfalse
\definecolor{editorviolet}{RGB}{99,47,132}
\newif\ifshoweditor
\showeditortrue

\newcommand{\mref}[1]{\ref{#1}}
\definecolor{revisiongreen}{RGB}{0,91,61}
\newif\ifshowrevisions
\showrevisionsfalse
\begin{document}
\title{Topology suppresses but does not destroy quantum magic}
\author{Antonio M. Garc\'ia-Garc\'ia}
\email{amgg@sjtu.edu.cn}
\affiliation{Shanghai Center for Complex Physics, School of Physics and Astronomy, Shanghai Jiao Tong University, Shanghai 200240, China}
\begin{abstract}
	A distinct signature of topology in quantum systems is its robustness to interactions or disorder. A well studied example is the persistence of topological features
	in the Kitaev chain with open boundary conditions upon the introduction of not too strong interactions. Here we study quantum magic of the topological ground state of this model. We compute analytically the anti-flatness (AF) and the recently introduced magic R\'enyi entropy (MRE) at half-filling in the so-called {\it sweet} spot at which hopping and pairing amplitudes are equal. We find that the leading contribution to the AF is linear in $L$ with a slope $m(g)=g^4/4+g^6/32+\cdots$ while the sub-leading in $L$ is a constant where $g=V/4\leq 1$ and $V$ is the interaction strength in units of the hopping. By contrast, in the non-topological case, the leading contribution is $g^2$ so topology suppresses magic. At the topological transition $g  = 1$, we find that $m(g)$ is continuous from the left but not differentiable. Its value at the transition $m(1)\approx0.38$ is below the Haar value ($m=1$). 
	Numerical results for chain sizes up to $L = 1000$ using DMRG techniques provide confirmation of the analytical results. An analytical calculation of the magic R\'enyi entropy (MRE), another indicator of magic that depends on the replica rotation angle $\zeta$, for $g \ll 1$ and any $\zeta$ and for any $g \leq 1$ and $\zeta \ll 1$, reveals it is proportional to the AF. The MRE, computed numerically outside this perturbative region, grows approximately linearly in $L$ with a slope smaller than that of a Haar's state. Topology suppresses quantum magic but the observed linear scaling with system size indicates that topology and abundant quantum magic can coexist. 
\end{abstract}
\maketitle

\section{Introduction}
Quantum magic was introduced \cite{kitaev2005,veitch2012,veitch2014,chitambar2019} in the context of quantum computing to quantify how efficiently a quantum state can be simulated by a classical computer. Magic is not only a theoretical concept, in the context of quantum computing it is now possible not only to measure it experimentally \cite{niroula2024,haug2023,oliviero2022measuring} but also to track phase transitions \cite{niroula2024} as a parameter is tuned.

Initially, quantum magic was quantified by Wigner negativity \cite{veitch2012,pashayan2015} and the mana \cite{veitch2014,zhang2024}. 
However, the interest in magic has transcended the context of quantum computing to become an emergent research area in theoretical physics \cite{liu2022} which has led to the introduction of easier to compute observables in a many-body context like the stabilizer R\'enyi entropy \cite{leone2022,leone2024} (SRE). More recently observables like the fermionic anti-flatness (AF) \cite{sierant2026b,robin2025,falcao2026,tirrito2024} and the magic R\'enyi entropy (MRE) \cite{Matsuda2026CFT} have been introduced that not only share with the SRE a relatively straightforward computational procedure of magic but also are especially suitable for many-body fermionic systems.

Explicit analytical and numerical results have been reported in conformal field theories \cite{hoshino2025}, states associated to the Sachdev-Ye-Kitaev model \cite{pengfei2026magictraversable,pengfei2026amagicthermofield,bera2025magicsyk,russomanno2025magicsyk,garcia2026a}, disordered spin chains \cite{falcao2026}, those around a many-body localization transition or Haar's states \cite{sierant2026b}.  Current results indicate that the AF of many-body fully quantum chaotic systems, either eigenstates of the Hamiltonian or states resulting from real or imaginary time evolution, scales linearly with system size \cite{sierant2026b,garcia2026a} with a prefactor that matches that of the Haar's state. However, subleading corrections \cite{garcia2026a} show some deviations with respect to the Haar's limit.

Even beyond this condensed-matter context, the generation of magic has been studied in certain scarred states \cite{ebner2026scars} of lattice gauge theories,  high energy scattering processes \cite{liu2025quantummagicquantumelectrodynamics,white2024magictopquark}, in quantum circuits \cite{turkeshi2025,bejan2025,sierant2026a}, in low dimensional quantum gravity configurations such as thermofield double state \cite{pengfei2026amagicthermofield}, traversable wormholes \cite{pengfei2026magictraversable} and black holes with an end-of-world-particle behind the horizon \cite{garcia2026a} by employing holographical dualities.  In the context of cosmology, it has been found \cite{haque2025inflationmagic} that fluctuations generated during inflation have no magic. It has also been speculated \cite{goto2022} that magic, together with quantum chaos, may be a necessary ingredient for the quantum emergence of space time. 

 One of the main motivations for this interest beyond quantum computation is that the state quantum magic is also an indicator of the complexity of the state in the sense of the extent in which the effect of interactions depart the state from a pure fermionic Gaussian state which can be diagonalized in a Bogoliubov basis and therefore has zero magic. In other words, the amount of magic provides an indication of the departure of the state, from that of an eigenstate of a Hamiltonian written in the {\it optimal} Bogoliubov basis. Indeed, the fermionic anti-flatness (AF)~\cite{sierant2026b} has a direct interpretation in these terms. It corresponds to four times the minimum, over all such bases, of the sum of the variances of the occupation number. The magic R\'enyi entropy (MRE)~\cite{Matsuda2026CFT} probes a similar departure from Gaussianity by measuring the entanglement generated when two identical copies are mixed.

 Thus magic can provide information on the state complexity which is complementary to that of entanglement that quantifies non-locality. 
 Fermionic magic and spatial entanglement therefore answer different questions~\cite{cao2025} since a Gaussian ground state may be entangled across a spatial cut even though its AF and fermionic MRE vanish.

Here, we study quantum magic in a different context: eigenstates of topological interacting systems.
Topological features generally occur in non-interacting systems and one of their defining features is the robustness to the addition of disorder and interactions which indeed make them appealing for quantum computing. Since topology survives in the presence of interactions and typically states of interacting systems have magic, it is important to clarify the impact of topology in the magic of quantum many body systems. Does the magic of topological states remain zero when interactions are switched on? Does the eventual transition to a non-topological state for sufficiently strong interactions align with a transition in magic? We answer these questions by computing analytically and numerically, using density-matrix renormalization group techniques (DMRG) \cite{White1992} and matrix product state sampling, the AF and the MRE for the one-dimensional interacting Kitaev chain \cite{kitaev2001} with open boundary conditions that has low-energy topological states. We will focus on the so-called sweet spot which is analytically tractable \cite{miao2017,knoll2017}. This model has a transition at a critical coupling \cite{ardonne2020kitaevphase,alicea2011} from a topologically nontrivial state at zero or weak coupling to a charge density wave (CDW) phase for sufficiently strong coupling. We shall focus on the topological phase and the transition only. We start by defining the model.


\section{Model}
\label{sec:model}
We consider spinless fermions on an open chain of $L$ sites,
\begin{align}
 H={}&-t\sum_{j=1}^{L-1}(c_j^\dagger c_{j+1}+\mathrm{H.c.})
 +\Delta\sum_{j=1}^{L-1}(c_jc_{j+1}+\mathrm{H.c.})\nonumber\\
 &+V\sum_{j=1}^{L-1}(n_j-\tfrac12)(n_{j+1}-\tfrac12)
 -\mu\sum_{j=1}^{L}(n_j-\tfrac12),
 \label{eq:H}
\end{align}
where $n_j=c_j^\dagger c_j$. We study repulsive interactions on the
solvable line $\Delta=t>0$ at half-filling $\mu=0$, and define the dimensionless coupling $g=V/(4t)$.
The ground state is topological \cite{miao2017,ardonne2020kitaevphase} for $0\leq g<1$. For $g >1$, the system is in a CDW phase~\cite{miao2017}. At the transition $g = 1$ the system behaves as a Luttinger liquid with a half-chain entanglement entropy that grows logarithmically with system size, while it saturates (area law) in the topological and CDW phases. We note pairing breaks particle-number
conservation but preserves fermion parity. Numerically we set $t=1$
and primarily use even parity with $L=0\pmod4$, which also selects the
absolute ground state at the transition. We study analytically and numerically the magic of the ground-state of this model for $0<g\leq1$ by computing the AF and MRE. 

For comparison, we shall also study the
number-conserving spinless $t$--$V$ Hubbard chain~\cite{Haldane1980} with the same hopping and
interaction normalization by setting $\Delta=0$ and fixing $N=L/2$ in the above model. We will focus on the Luttinger liquid region $0<g<1/2$ while in the topological Kitaev chain the topological region extends to $g=1$.

\begin{figure*}[t]
\includegraphics[width=\textwidth]{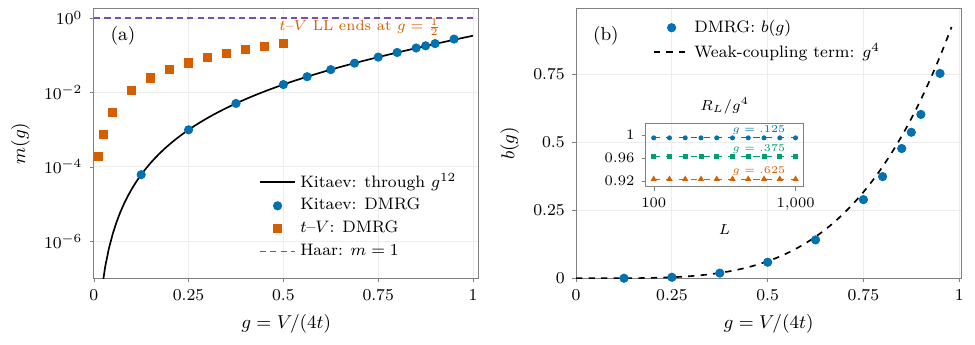}
\caption{(a) Coefficient $m(g)$ of the leading extensive term in the AF $\AF =m(g) L +\ldots$ at
$g=V/(4t)$. The black curve is the analytical prediction in powers of $g$ through $g^{12}$ Eq.~\eqref{eq:weak}.
Circles are numerical DMRG results employing sizes from $L = 100$ to $L = 1000$.
Squares show the number-conserving $t$--$V$ comparison at the same $g$. The transition in the $t$--$V$ model occurs at $g=1/2$ where the Luttinger liquid phase terminates. At this same coupling, the AF slopes are $0.2073$ for the $t$--$V$ chain and $0.01625$ for the Kitaev chain. The dashed line shows the Haar value $m=1$.
(b) Subleading constant $b(g)$ (blue points) obtained by fitting the DMRG numerical $\AF$ for sizes  between $100$ and
$1000$ to $\AF_L=mL+b$ with $b, m$ fitting parameters.
The dashed curve is the analytical perturbative prediction $g^4$ Eq.~\eqref{eq:af-finite-weak}. Inset: $R_L/g^4$, where $R_L=\AF_L-m(g)L$, with
$m(g)$ evaluated from the analytical determinant sum in Eq.~\eqref{eq:main-mseries} and not from the resulting expansion in $g$ in the (a) panel. Horizontal dashed lines show $b_{\rm fit}/g^4$. The agreement with the perturbative $g \ll 1$ analytical result $R_L/g^4 = 1$ is very good even for values not far from $g = 1$.}

\label{fig:af}
\end{figure*}

\section{Fermionic antiflatness}
\label{sec:af}
We define $C_{ij}=\langle c_i^\dagger c_j\rangle$ and
$F_{ij}=\langle c_i c_j\rangle$, where $\langle \ldots \rangle$ denotes an expectation value with respect to the normalized ground state, and Majorana fermions $\gamma_{2j-1}=c_j+c_j^\dagger$,
$\gamma_{2j}=i(c_j^\dagger-c_j)$ and covariance
$\Gamma_{ab}=\tfrac{i}{2}\langle[\gamma_a,\gamma_b]\rangle$. The
$k=1$ antiflatness~\cite{sierant2026b} is given by 
\begin{align}
 \AF_L&=L-\tfrac12\norm{\Gamma}_F^2\nonumber\\
 &=4\left[\Tr C-\sum_{ij}|C_{ij}|^2-\sum_{ij}|F_{ij}|^2\right].
 \label{eq:AFphysicalCF}
\end{align}
Therefore, its calculation is expressed in terms of two-point functions.  For pure
states, $0\leq\AF_L\leq L$ and it vanishes for Gaussian states. For complex Haar-random pure states in a fixed fermion-parity sector, the ensemble-averaged AF including finite size corrections is
$L-L(2L-1)/(2^{L-1}+1)$ for $L\geq4$~\cite{sierant2026b}. The
slope of the leading term is one and the subleading correction is exponentially small in $L$.
We note that the AF has a direct interpretation as a probe of the state complexity mentioned in the introduction.  
In any Majorana basis $4p_j(1-p_j)=1-\Gamma_{2j-1,2j}^2$.
The sum of these squared matrix elements is at most
$\|\Gamma\|_F^2/2$ and reaches that value in the $2\times2$ block
canonical form of $\Gamma$. More specifically,
we consider a
	Bogoliubov basis $q_j$, obtained by a linear canonical transformation of
	the physical fermions, and let $p_j=\langle q_j^\dagger q_j\rangle$.
	Measuring the occupation of mode $j$ gives either zero or one, so its
	variance is $p_j(1-p_j)$. The fermionic
	anti-flatness~\cite{sierant2026b} satisfies
	$\AF_L/4=\min_{\{q_j\}}\sum_{j=1}^L p_j(1-p_j)$.
	A pure Gaussian state has a basis in which every mode is certainly empty
	or certainly occupied so the AF is zero. A positive minimum thus measures
	the occupation fluctuations that no Bogoliubov change of basis can remove.

\subsection{Analytical AF in the topological phase}
The strategy to  compute the AF analytically follows the original approach \cite{miao2017} to compute correlation functions involving two Jordan--Wigner transformations and an intermediate spin rotation that
map the Hamiltonian at $\Delta=t$, $\mu=0$ to
$H_{\mathrm a}=-\mathrm it\sum_j(a_{j+1}b_j+g a_jb_{j+1})$,
where $a_j,b_j$ are auxiliary Majoranas~\cite{miao2017,Lieb1961}.
Their ground state is Gaussian, but the original bilinears entering
Eq.~\eqref{eq:AFphysicalCF} become products of auxiliary Majoranas so the AF does not vanish.
By employing Wick's theorem these products are written as determinants of non-interacting Green's functions.
More explicitly, see Supplemental Material for more details, 
the two point ground state Green's function $G_d$ of the non-interacting auxiliary Majoranas and the mentioned determinants are given by,
\begin{align}
	G_d(g)&:=\langle\mathrm i a_{j+d}b_j\rangle,\nonumber\\
	&=\int_{-\pi}^{\pi}\frac{dk}{2\pi}\,e^{-ikd}
	\frac{e^{ik}+g e^{-ik}}{\sqrt{1+g^2+2g\cos2k}},\nonumber\\
	D_n(g)&=\det[G_{2(a-b)+1}(g)]_{a,b=0}^{n-1},
	\qquad D_0=1.
	\label{eq:main-GD}
\end{align}

To distinguish the finite open chain from its infinite-chain limit, we write its physical
correlations as $C^{(L)},F^{(L)}$, and their translation-invariant infinite-chain
limits as $C^{(\infty)},F^{(\infty)}$. The two original-Majorana
correlators needed in AF are, for a real ground state and $i<j$,
\begin{align}
	\langle\mathrm i B_i A_j\rangle&=2(F_{ij}-C_{ij}),\nonumber\\
	\langle\mathrm i A_i B_j\rangle&=2(C_{ij}+F_{ij}),
	\label{eq:main-two-bilinears}
\end{align}
Here the physical Majorana operators are
\begin{equation}
 A_j=c_j+c_j^\dagger,\qquad
 B_j=\mathrm i(c_j^\dagger-c_j).
 \label{eq:main-physical-Majoranas}
\end{equation}
After the two mappings, these become two different products of auxiliary
Majoranas. For $j-i=r=2n+1$, Wick's theorem gives their magnitudes in the $L \to \infty$ chain as
\begin{align}
	2|F^{(\infty)}_{i,i+r}-C^{(\infty)}_{i,i+r}|&=|G_rD_n|,\nonumber\\
	2|C^{(\infty)}_{i,i+r}+F^{(\infty)}_{i,i+r}|&=|G_{-r}D_{n+1}|.
	\label{eq:main-two-determinants}
\end{align}
For the symmetry-preserving open-chain state, $C^{(L)}_{ii}=1/2$,
$F^{(L)}_{ii}=0$, and both correlations vanish at nonzero even
separations. Therefore, Eq.~\eqref{eq:AFphysicalCF} gives the exact
expression of the AF,
\begin{equation}
	\AF_L=L-8\sum_{\substack{1\leq r<L\\r\ {\rm odd}}}
	\sum_{i=1}^{L-r}\bigl[|C^{(L)}_{i,i+r}|^2+|F^{(L)}_{i,i+r}|^2\bigr].
	\label{eq:main-AF-pairs}
\end{equation}
There are $L-r$ unordered site pairs at separation $r$. From Eqs.~\eqref{eq:main-two-determinants} and \eqref{eq:main-AF-pairs}, we obtain an explicit AF expression in terms of $G_d$ and $D_n$:
\begin{align}
	\AF_L(g)={}&L-\sum_{n=0}^{N_L}(L-2n-1)\nonumber\\
	&\quad\times\bigl[G_{2n+1}^2D_n^2+G_{-(2n+1)}^2D_{n+1}^2\bigr]
	+\mathcal E_L(g),
	\label{eq:main-AF-GD}
\end{align}
where $N_L=\lfloor(L-2)/2\rfloor$. Here $\mathcal E_L$ is the difference
between the exact open-chain result and the displayed infinite-chain correlation
sum. It obeys $\mathcal E_L/L\to0$ for each fixed $0\leq g\leq1$, as proved
in the Supplemental Material. 

We denote the squared-correlation contribution from two sites of the $L \to \infty$ chain separated by $r=2n+1$ by
\begin{align}
	a_n(g)&:=8\bigl[|C^{(\infty)}_{i,i+r}|^2+|F^{(\infty)}_{i,i+r}|^2\bigr]\nonumber\\
	&=G_r^2D_n^2+G_{-r}^2D_{n+1}^2.
	\label{eq:main-physical-strings}
\end{align}
Dividing Eq.~\eqref{eq:main-AF-GD} by $L$ gives
\begin{equation}
	\frac{\AF_L(g)}L=1-\sum_{n=0}^{N_L}
	\left(1-\frac{2n+1}{L}\right)a_n(g)+o(1).
	\label{eq:main-AF-an}
\end{equation}
The bounds $|D_n|\leq1$ and $\sum_d|G_d|^2=1$ imply
$0\leq a_n\leq G_{2n+1}^2+G_{-(2n+1)}^2$. The sum of these upper
bounds over all $n$ is finite. For each fixed $g$, terms at sufficiently
large separation therefore have an arbitrarily small total contribution, uniformly
in the chain length $L$. We may therefore take $L\to\infty$ inside
the sum in Eq.~\eqref{eq:main-AF-an}, obtaining
\begin{equation}
	m(g)=\lim_{L\to\infty}\frac{\AF_L(g)}L
	=1-\sum_{n=0}^{\infty}a_n(g).
	\label{eq:main-mseries}
\end{equation}
The Supplemental Material gives the explicit operator products, finite
open-chain Wick determinants, and the proof that $\mathcal E_L/L\to0$.
We now proceed to expand Eq.~\eqref{eq:main-mseries} in powers of $g$.
For $|g|<1$, expanding the two binomial factors in
$e^{ik}(1+ge^{-2ik})^{1/2}(1+ge^{2ik})^{-1/2}$ gives
\begin{equation}
G_{2r+1}(g)=\sum_{\substack{a,b\geq0\\b-a=r}}
\binom{1/2}{a}\binom{-1/2}{b}g^{a+b}.
\label{eq:main-binomial}
\end{equation}
Inserting these coefficients into the finite determinants shows explicitly
how the quadratic contribution cancels:
\begin{align}
a_0(g)&=1-\tfrac14g^2-\tfrac3{32}g^4+O(g^6),\nonumber\\
a_1(g)&=\tfrac14g^2-\tfrac{19}{64}g^4+O(g^6),\nonumber\\
a_2(g)&=\tfrac9{64}g^4+O(g^6).
\label{eq:main-cancellation}
\end{align}
Here $a_0,a_1,a_2$ are the squared-correlation contributions from sites
separated by one, three, and five lattice spacings. The decrease
$-g^2/4$ at separation one is exactly compensated by $+g^2/4$ at
separation three. Their sum is $1-g^4/4+O(g^6)$, so Eq.~\eqref{eq:main-mseries}
starts at fourth order. Continuing this calculation to higher orders, we obtain
\begin{align}
m(g)={}&\frac{g^4}{4}+\frac{g^6}{32}+\frac{g^8}{32}\nonumber\\
&+\frac{89g^{10}}{8192}+\frac{1437g^{12}}{131072}
+O(g^{14}).
\label{eq:weak}
\end{align}
We stress that all displayed
coefficients follow from Eq.~\eqref{eq:main-binomial} and the evaluation of finite
determinants, without any fitting. Indeed, see Figure~\ref{fig:af}(a), using only the
five displayed terms we observe an excellent agreement with the DMRG numerical results, see Sec.~\ref{sec:dmrg} for details of the DMRG calculation. Small deviations near $g=1$ reflect this truncation rather than a failure of the analytical representation of the anti-flatness.
\subsubsection{The subleading in $L$ correction to the $\AF$ in the $g \ll1$ limit}
\label{sec:af-finite-weak}
We now turn to the study of the subleading contribution to the AF in the large $L$ limit. For that purpose, we restrict ourselves to the perturbative $g \ll 1$ region and perform a full analytical calculation of the AF by performing an expansion in $g$ of the physical ground state at fixed $L$ and then
evaluating Eq.~\eqref{eq:AFphysicalCF} explicitly. We write $H=H_0+gW$, where
$W=\sum_{j=1}^{L-1}W_j$ and
$W_j=-tA_jB_jA_{j+1}B_{j+1}$. The physical Majorana
operators are defined in Eq.~\eqref{eq:main-physical-Majoranas}.
At $g=0$, the canonical Bogoliubov operators
\begin{align}
 q_j&=\tfrac12(B_j+iA_{j+1}),\quad 1\leq j\leq L-1,\nonumber\\
 H_0&=t\sum_{j=1}^{L-1}(2q_j^\dagger q_j-1)
 \label{eq:mre-dimers}
\end{align}
diagonalize the physical noninteracting Hamiltonian. Since $t>0$,
its ground state has every positive-energy $q_j$ mode empty.
The unpaired Majoranas $A_1,B_L$ form a zero-energy mode. Writing
the specified physical parity as $s=\pm1$, we choose
$q_0=(A_1+i sB_L)/2$. With
$P=(-1)^{\sum_j n_j}$, these conventions give
$P=s\prod_{j=0}^{L-1}(1-2q_j^\dagger q_j)$.
Thus the unique ground state in that parity sector is the common
vacuum $q_j|\Omega\rangle=0$ for $j=0,\ldots,L-1$, with
$E_0=-t(L-1)$; $s=+1$ denotes even parity and $s=-1$ odd parity.

This quasiparticle vacuum is not the original fermion vacuum or a
single occupied configuration of the $c_j$ modes. The pairing term
in $H_0$ mixes particle numbers. Explicitly, in the ordered physical
occupation basis it is
\begin{equation}
 |\Omega\rangle=2^{-(L-1)/2}
 \sum_{\substack{I\subset\{1,\ldots,L\}\\(-1)^{|I|}=s}}
 \left(\prod_{j\in I}^{\nearrow}c_j^\dagger\right)|0_c\rangle,
 \label{eq:af-physical-dimer-vacuum}
\end{equation}
where $c_j|0_c\rangle=0$ and the product is ordered by increasing
site index. Direct substitution gives $q_j|\Omega\rangle=0$.
Products of $q_j^\dagger$ acting on this vacuum create the excited
states used below. These $q_j$ are linear Bogoliubov combinations
of the original physical fermions, not the auxiliary Majoranas
introduced by the two Jordan--Wigner transformations.

We first construct the perturbed state in the $g \ll 1$ limit by ordinary
Rayleigh--Schr\"odinger perturbation theory. The reduced resolvent and
perturbation calculation below are restricted to the fixed parity
sector where $|\Omega\rangle$ is nondegenerate.
Define the projector and positive reduced resolvent
\begin{align}
 \mathcal Q_0&=1-|\Omega\rangle\langle\Omega|,\nonumber\\
 R_0&=\mathcal Q_0(H_0-E_0)^{-1}\mathcal Q_0\nonumber\\
 &=\sum_{\alpha\ne0}\frac{|\alpha\rangle\langle\alpha|}{E_\alpha-E_0}.
 \label{eq:af-reduced-resolvent}
\end{align}
The inverse is restricted to the excited states $|\alpha\rangle$ of
$H_0$ in the chosen parity sector. To evaluate $W|\Omega\rangle$
explicitly, write $q_0=(A_1+i sB_L)/2$, with $s=\pm1$ chosen as above,
and $n_j^q=q_j^\dagger q_j$. The inverse transformation is
\begin{align}
 B_j&=q_j+q_j^\dagger,\qquad
 A_{j+1}=i(q_j^\dagger-q_j),\nonumber\\
 A_1&=q_0+q_0^\dagger,\qquad
 B_L=i s(q_0^\dagger-q_0).
 \label{eq:af-inverse-dimers}
\end{align}
In particular, $B_jA_{j+1}=i(1-2n_j^q)$. Hence
\begin{equation}
 W_j=-itA_j(1-2n_j^q)B_{j+1}.
 \label{eq:af-W-dimer}
\end{equation}
The operators $A_j$ and $B_{j+1}$ involve modes different from $q_j$,
so $n_j^q$ commutes with both and annihilates $|\Omega\rangle$. The two remaining
Majoranas create a pair in distinct modes:
\begin{align}
 W_j|\Omega\rangle
 &=tq_{j-1}^\dagger q_{j+1}^\dagger|\Omega\rangle,
       &&2\le j\le L-2,\nonumber\\
 W_1|\Omega\rangle
 &=-itq_0^\dagger q_2^\dagger|\Omega\rangle,\nonumber\\
 W_{L-1}|\Omega\rangle
 &=-istq_0^\dagger q_{L-2}^\dagger|\Omega\rangle.
 \label{eq:af-W-vacuum}
\end{align}
All these pair-excited states are orthogonal to the common
$q$-vacuum, so $E^{(1)}=\langle\Omega|W|\Omega\rangle=0$.
The interior pairs cost $4t$, whereas each end pair costs $2t$
because $q_0$ has zero energy.

The sign of the first-order state correction follows directly by
inserting $|\psi_g\rangle=|\Omega\rangle+g|u_1\rangle+\cdots$
and $E_g=E_0+gE^{(1)}+\cdots$ into the eigenvalue equation:
\begin{equation}
 (H_0-E_0)|u_1\rangle=-(W-E^{(1)})|\Omega\rangle.
 \label{eq:af-first-order-equation}
\end{equation}
Choosing $\langle\Omega|u_1\rangle=0$ and applying the positive
resolvent $R_0$ therefore gives $|u_1\rangle=-R_0W|\Omega\rangle$.
At second order, projection orthogonal to $|\Omega\rangle$ gives
$R_0(W-E^{(1)})R_0W|\Omega\rangle$. Since $E^{(1)}=0$, normalization
then yields
\begin{align}
 |\psi_g\rangle&=|\Omega\rangle+g|u_1\rangle
                   +g^2|u_2\rangle+O_L(g^3),\nonumber\\
 |u_1\rangle&=-R_0W|\Omega\rangle,\nonumber\\
 |u_2\rangle&=R_0WR_0W|\Omega\rangle
              -\tfrac12\langle u_1|u_1\rangle|\Omega\rangle.
 \label{eq:af-RS-state}
\end{align}
Thus the nonzero ordered-pair coefficients in
$|u_1\rangle=\sum_{i<j}a_{ij}q_i^\dagger q_j^\dagger|\Omega\rangle$
are
\begin{equation}
 a_{j-1,j+1}=-\tfrac14,\qquad
 a_{0,2}=\tfrac{i}{2},\qquad a_{0,L-2}=\tfrac{is}{2},
 \label{eq:af-first-order-pairs}
\end{equation}
with $2\le j\le L-2$. Here $s=+1$ for even physical parity and
$s=-1$ for odd physical parity, as in $q_0=(A_1+i sB_L)/2$.
We use even $L\ge6$, for which these end and interior pair labels
are distinct.

This first-order state correction agrees with a Gaussian change of
state through order $g$ since $|u_1\rangle=K_1|\Omega\rangle$ with
\begin{equation}
 K_1=\sum_{i<j}\bigl(a_{ij}q_i^\dagger q_j^\dagger
                         -a_{ij}^*q_jq_i\bigr),
 \label{eq:af-K1}
\end{equation}
$e^{gK_1}|\Omega\rangle=|\Omega\rangle+g|u_1\rangle+O_L(g^2)$.
A quadratic fermionic unitary such as $\exp{(g K_1)}$ rotates the Majorana covariance matrix orthogonally so it leaves the AF unchanged.

This can be shown explicitly by expressing the AF Eq.~\eqref{eq:AFphysicalCF}  in terms of the related
$q$ basis,
\begin{equation}
	\AF_L=4\left[\langle N_q\rangle
	-\sum_{ij}|\langle q_i^\dagger q_j\rangle|^2
	-\sum_{ij}|\langle q_iq_j\rangle|^2\right],
	\label{eq:af-q-bilinears}
\end{equation}
where $N_q=\sum_{i=0}^{L-1}q_i^\dagger q_i$ and the expectation values are taken with respect to the perturbed state $|\psi_g \rangle$. These correlators can be easily evaluated to give 
\begin{align}
 \langle N_q\rangle&=2Bg^2+O_L(g^3),\nonumber\\
 \sum_{ij}|\langle q_iq_j\rangle|^2&=2Bg^2+O_L(g^3),\nonumber\\
 \sum_{ij}|\langle q_i^\dagger q_j\rangle|^2&=O_L(g^4).
 \label{eq:af-quadratic-cancellation}
\end{align}
where
$B=\sum_{i<j}|a_{ij}|^2$.
The AF therefore cancels at order $g^2$. We now turn to the calculation of the AF including the perturbative second order correction to the ground state. In order to simplify the calculation, we remove the linear in $g$ contribution to $|\psi_g\rangle$ by a unitary transformation. We start with some definitions,  
\begin{align}
 |I\rangle&=q_{i_1}^\dagger\cdots q_{i_p}^\dagger|\Omega\rangle,\nonumber\\
 \Pi_p&=\sum_{\substack{I\subset\{0,\ldots,L-1\}\\|I|=p}}
 |I\rangle\langle I|,\qquad p=2,4.
 \label{eq:af-number-projectors}
\end{align}
where $I=\{i_1<\cdots<i_p\}\subset\{0,\ldots,L-1\}$.
These are orthogonal projectors onto exactly two and four occupied
$q$ modes.

We set
$|r_2\rangle=|u_2\rangle-\tfrac12K_1^2|\Omega\rangle$.
The coefficients $b_{ij}$ are defined by its two-particle component,
$\Pi_2|r_2\rangle=\sum_{i<j}b_{ij}q_i^\dagger q_j^\dagger|\Omega\rangle$.
The mentioned transformation is defined by, 
\begin{align}
 K_2&=\sum_{i<j}\bigl(b_{ij}q_i^\dagger q_j^\dagger
                         -b_{ij}^*q_jq_i\bigr),\nonumber\\
 S_g&=e^{gK_1+g^2K_2},\qquad
 S_g^\dagger=e^{-gK_1-g^2K_2}.
 \label{eq:af-Gaussian-S}
\end{align}
By construction, $K_2|\Omega\rangle=\Pi_2|r_2\rangle$.
Expanding the Gaussian unitary therefore gives
\begin{align}
 S_g^\dagger|\psi_g\rangle
 &=|\Omega\rangle+g^2\bigl(|r_2\rangle-\Pi_2|r_2\rangle\bigr)
       +O_L(g^3)\nonumber\\
 &=|\Omega\rangle+g^2\Pi_4|r_2\rangle+O_L(g^3).
 \label{eq:af-projector-cancellation}
\end{align}
The vacuum component of $|r_2\rangle$ is zero because
$\langle\Omega|K_1^2|\Omega\rangle=-\langle u_1|u_1\rangle$.
Its two-particle component is removed explicitly by $\Pi_2$ in the
first line, leaving the four-particle component selected by $\Pi_4$.
At this order two applications of $W$ create at most four excitations.
Only the four-quasiparticle amplitude left after subtracting $K_1^2|\Omega\rangle/2$ contributes to the leading AF.

A state vector has an arbitrary overall phase. We choose that phase
so that $\langle\Omega|S_g^\dagger|\psi_g\rangle$ is real and positive;
this is possible for sufficiently small $g$, since the overlap tends
to one at $g=0$. This convention changes no expectation value and
makes the vacuum coefficient below the positive normalization factor
$\mathcal N_g$. The normalized transformed state is therefore

\begin{align}
 |\bar\psi_g\rangle&:=S_g^\dagger|\psi_g\rangle\nonumber\\
 &=\mathcal N_g\left(|\Omega\rangle+
                   \sum_{|I|=4}\kappa_I|I\rangle+O_L(g^3)\right),\nonumber\\
 |I\rangle&=\prod_{\alpha=1}^4q_{i_\alpha}^\dagger|\Omega\rangle,
 \quad i_1<i_2<i_3<i_4,\nonumber\\
 \kappa_I&=g^2\langle I|r_2\rangle,\quad
 w:=\sum_{|I|=4}|\kappa_I|^2,\nonumber\\
 \mathcal N_g&=1-\tfrac12w+O_L(g^5).
 \label{eq:mre-fourqp}
\end{align}
The remainder inside parentheses is orthogonal to $|\Omega\rangle$.
After some algebraic manipulations, we find,
\begin{equation}
 w=(L-4)\frac{g^4}{64}+2\frac{g^4}{16}
   =\frac{L+4}{64}g^4.
 \label{eq:af-fourqp-weight}
\end{equation}
We are now ready to express the AF Eq.~(\ref{eq:af-q-bilinears}) in terms of the state $|{\bar \psi}_g \rangle$ above where the operators $q_i$ were defined earlier and all expectation values are taken with respect to $|\bar\psi_g\rangle$. Since $N_q|I\rangle=4|I\rangle$,
$\langle N_q\rangle=4w+O_L(g^5)$. A bilinear cannot connect the
vacuum to four excitations. Moreover,  the expectation values in the second and third terms are respectively $O_L(g^4)$ and $O_L(g^3)$ so their
squares do not contribute through order $g^4$. We obtain
\begin{equation}         
 \AF_L(g)=16w+O_L(g^5)=\frac{L+4}{4}g^4+O_L(g^5).
 \label{eq:af-finite-weak}
\end{equation}
The leading extensive term is $Lg^4/4$ and the sub-leading correction $b(g)=g^4$ is constant in $L$.  This is a weak-coupling expansion at fixed even $L\geq6$; it does not establish a uniform remainder as $L\to\infty$. The constant $b(g)$ can receive higher-order corrections in $g$. However, this analytical $b(g)$, depicted in Fig.~\ref{fig:af}(b), shows a good agreement with the numerical DMRG even beyond its strict limit of applicability.

\subsubsection{Analytical calculation close to the topological transition $g \to 1$}
\begin{figure*}[t]
\includegraphics[width=\textwidth]{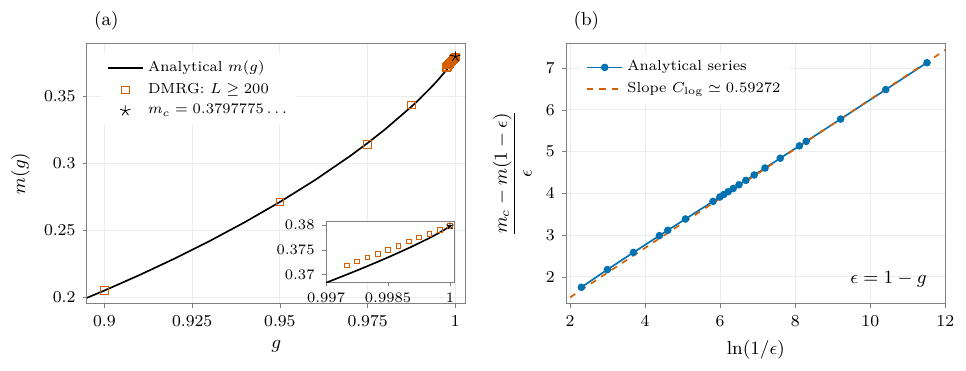}
\caption{Continuity and non-differentiability of $m(g)$ at the transition. (a) The analytical determinant sum in
Eq.~\eqref{eq:main-mseries} approaches $m_c=m(1) \approx {0.37978} $ Eq.~(\ref{eq:mc-main}) continuously.
Squares are the numerical slopes obtained by fitting the DMRG results, for $L \geq 200$, to $\AF_L=m_{\rm eff}L+b$. The inset magnifies the remaining
difference from the infinite-size analytical result.
(b) The left difference quotient
$[m_c-m(1-\epsilon)]/\epsilon$ grows with $\ln(1/\epsilon)$ for
$\epsilon=1-g\leq0.1$. This quotient defines the left derivative of $m$ at
the endpoint when the limit exists.
The dashed guide is $C_{\log}\ln(1/\epsilon)+c$, with the analytical
coefficient $C_{\log}$ and an adjustable offset $c$. The observed linear behavior indicates a divergence in the derivative so $m(g)$ is not differentiable at the transition.}

\label{fig:critical}
\end{figure*}

We now turn to the analytical evaluation of the AF in the $g \to 1$ limit that requires the explicit evaluation of Eq.~\eqref{eq:main-mseries}. At a specified $g$, one evaluates the Fourier
integrals in Eq.~\eqref{eq:main-GD}, forms the finite determinants
$D_n(g)$, and sums $a_n(g)$ until the omitted distances contribute less
than the prescribed tolerance. The omitted sum is bounded as described
below and in the Supplemental Material. This procedure retains the
full $g$ dependence of each term. We use it for
the near-critical comparison displayed in Fig.~\ref{fig:critical}, where the
low-order polynomial is insufficient. 

\subsubsection{Comparison with a non-topological model: Topology suppresses magic}
In order to isolate features of magic in the Kitaev chain related to topology, we now study the AF for its non-topological analogue, the number-conserving $t$--$V$ chain~\cite{Haldane1980,MotegiSakai2007}. Following exactly the same procedure as for the Kitaev chain, we compute analytically the AF in the $g \ll 1$ limit.

We shall see that in this case the interaction creates two-particle--two-hole excitations of the Fermi sea already at first order in $g \ll 1$ leading to an AF whose leading contribution in the large $L$ limit is still linear in $L$ but with a slope $m(g) \sim g^2$ instead of the quartic dependence observed in the Kitaev chain. Therefore, topology strongly suppresses magic, at least in the studied Kitaev chain, because $g < 1$ so the quartic term is parametrically smaller than the quadratic one.

We use a ring with
periodic boundary conditions when $L/2$ is odd and antiperiodic
boundary conditions when $L/2$ is even. These boundary conditions
give a nondegenerate finite-size Fermi sea for calculating the bulk
coefficient $m(g)$. We work throughout in the momentum representation,
with
\begin{equation}
 c_k=\frac{1}{\sqrt L}\sum_{j=1}^L e^{-ikj}c_j,
 \qquad k=\frac{2\pi n+\theta}{L},
 \label{eq:tv-fourier-definition}
\end{equation}
where $\theta=0$ or $\pi$ for periodic or antiperiodic boundary
conditions, respectively, with the $L$ distinct single-particle
momenta represented in $[-\pi,\pi)$. The noninteracting ground state is
$|F\rangle=\prod_{h\in\mathcal H}c_h^\dagger|0\rangle$, where
$\mathcal H=\{h:|h|<\pi/2\}$ is the occupied set and its complement
$\mathcal P$ contains the empty momenta. The full Hamiltonian is
$H=H_0+gW_{tV}$, with both terms expressed in this momentum basis:
\begin{align}
 H_0&=\sum_k\epsilon_k c_k^\dagger c_k,
 \qquad \epsilon_k=-2t\cos k,\nonumber\\
 W_{tV}&=\frac{4t}{L}\sum_{k,k',Q}\cos Q\,
 c_{k+Q}^\dagger c_{k'-Q}^\dagger c_{k'}c_k\nonumber\\
 &\qquad-4tN+tL.
 \label{eq:tv-momentum-H}
\end{align}
Here $N=\sum_k c_k^\dagger c_k=L/2$, the transfer momentum is
$Q=2\pi n/L$ with $n=0,\ldots,L-1$, and all momentum sums are understood
modulo $2\pi$.
The last two terms in $W_{tV}$ come from the half-filling offsets
in Eq.~\eqref{eq:H} and are constant in the fixed-$N$ sector.
First-order standard Rayleigh--Schr\"odinger perturbation theory as that employed for the Kitaev chain gives
\begin{equation}
 |\psi_g\rangle=|F\rangle+g\sum_e b_e|e\rangle+O_L(g^2),
 \qquad b_e=\frac{\langle e|W_{tV}|F\rangle}{E_F-E_e}.
 \label{eq:tv-state}
\end{equation}
Here $E_F=\sum_{h\in\mathcal H}\epsilon_h$, and the excited determinants are
\begin{equation}
 |e\rangle=|p_1p_2;h_1h_2\rangle
 :=c_{p_1}^\dagger c_{p_2}^\dagger c_{h_2}c_{h_1}|F\rangle,
 \label{eq:tv-excited-state-definition}
\end{equation}
with $h_1<h_2$ in $\mathcal H$ and $p_1<p_2$ in $\mathcal P$.
Thus each occupied and empty pair is counted once, and
$E_e-E_F=\epsilon_{p_1}+\epsilon_{p_2}-\epsilon_{h_1}-\epsilon_{h_2}$.
The $p,h$ labels denote particle and hole momenta, respectively.

Momentum conservation excludes a single particle--hole excitation.
The explicit ordering in Eq.~\eqref{eq:tv-excited-state-definition} gives
\begin{align}
 \langle e|W_{tV}|F\rangle
 &=\frac{8t}{L}\,[\cos(p_1-h_1)-\cos(p_1-h_2)]
 \nonumber\\[-2pt]
 &\hspace{12mm}\times\delta_{p_1+p_2,h_1+h_2},
 \label{eq:tv-matrix-element}
\end{align}
Due to translation symmetry and particle-number conservation, the AF adopts the particularly simple form
$\AF_L=4\sum_k n_k(1-n_k)$, where
$n_k:=\langle\psi_g|c_k^\dagger c_k|\psi_g\rangle$ and
$\langle\psi_g|\psi_g\rangle=1$.
Equation~\eqref{eq:tv-state} specifies this normalized state only
through first order. 
Writing $B=\sum_e|b_e|^2$ and choosing the phase so that
$\langle F|\psi_g\rangle$ is real and positive, normalization fixes
this component as
\begin{align}
 |\psi_g\rangle={}&
 (1-\tfrac12g^2B)|F\rangle+g\sum_e b_e|e\rangle\nonumber\\
 &+g^2|v_2\rangle+O_L(g^3),
 \label{eq:tv-state-normalized}
\end{align}
where $\langle F|v_2\rangle=0$. Since $c_k^\dagger c_k$ is
diagonal in this occupation basis,
$\langle F|c_k^\dagger c_k|v_2\rangle=0$.
Each $|e\rangle$ contributes two occupied particle momenta and
two depleted hole momenta, so the standard fermionic algebra gives
\begin{equation}
 \AF_L=16g^2\sum_e|b_e|^2+O_L(g^3).
 \label{eq:tv-depletion}
\end{equation}

Therefore AF is quadratic in $g$ because of the presence of non-Gaussianities in the form of four-quasiparticle terms acting on the non-interacting ground state. 
We first extract the coefficient of $g^2$ at fixed $L$. For that purpose,  we divide that coefficient by $L$ and then take the thermodynamic limit which allow us to sums over momentum sums into integrals leading to,
\begin{equation}
 \lim_{L\to\infty}\frac1L\lim_{g\to0}\frac{\AF_L(g)}{g^2}=\beta.
	\label{eq:tv-af-lL}
	\end{equation}
	where
\begin{align}
 \beta 
 &=\frac{128}{\pi^3}\int_0^{\pi/2}\frac{da}{\sin^2a}
 \int_0^a dx\int_0^a dy\,
 \frac{\sin^2x\sin^2y}{(\cos x+\cos y)^2}.
 \label{eq:tv-threefold-response}
\end{align}
The integrals can be solved exactly leading to 
 $\beta =\frac{16(4\ln2-2)}{\pi^2}\approx1.252$.
As an example of the stark difference between topological and non-topological models, at $g=1/4$, the slope in the $t-V$ model $m(1/4) =0.06199$
is approximately $63$ times the value in the Kitaev chain $0.00098468$. Both values are much smaller than the Haar's state limit $m =1$.  

\subsection{Continuity and non-differentiability of $m(g)$ at the topological transition of the Kitaev chain}
As mentioned earlier, the repulsive interacting Kitaev chain has a transition \cite{miao2017,ardonne2020kitaevphase,alicea2011} at $g=1$ separating a topological phase from a charge density wave phase ($g>1$). At the transition, the scaling of the entanglement-entropy with system size is logarithmic, typical of a Luttinger liquid, while it is area-law in both the topological and the charge density wave regions. We did not observe any transition in the AF for $g <1$ so we now address this question at criticality $g \approx 1$ that is approached from the topological phase $g < 1$.

For clarity, we define the Fourier factor in Eq.~\eqref{eq:main-GD} by
\begin{align}
\varphi_g(k)&:=\frac{e^{ik}+ge^{-ik}}{|e^{ik}+ge^{-ik}|},\nonumber\\
G_d(g)&=\int_{-\pi}^{\pi}\frac{dk}{2\pi}\,e^{-ikd}\varphi_g(k).
\label{eq:main-phi-definition}
\end{align}
At $g=1$,  
$\varphi_1(k)=\operatorname{sgn}(\cos k)$ and
$G_d(1)=2\sin(\pi d/2)/(\pi d)$ for $d\ne0$ and $G_0(1)=0$.
For the matrix defining $D_n$, this gives
\begin{equation}
G_{2(a-b)+1}(1)=\frac{2(-1)^{a-b}}{\pi[2(a-b)+1]}.
\end{equation}
After removing the row and column signs, the entries are proportional
to $1/(x_a+y_b)$, with $x_a=2a$ and $y_b=1-2b$.
This matrix is in the Cauchy form so its determinant is
known explicitly as a ratio of products of pairwise differences and
sums which in the present case gives
\begin{equation}
d_n:=D_n(1)=\left(\frac2\pi\right)^n
\frac{\prod_{0\leq a<b<n}4(b-a)^2}
{\prod_{a,b=0}^{n-1}|2(a-b)+1|}.
\label{eq:main-critical-product}
\end{equation}
In particular, $d_0=1$, $d_1=2/\pi$ and $d_2=16/(3\pi^2)$.
Taking the ratio of successive products yields
\begin{equation}
\frac{d_{n+1}}{d_n}
=\frac2\pi\prod_{k=1}^{n}\frac{4k^2}{4k^2-1}.
\label{eq:main-critical-d}
\end{equation}
Substituting these coefficients into the AF expression
Eq.~\eqref{eq:main-mseries} gives
\begin{align}
m_c&=1-\frac4{\pi^2}\sum_{n=0}^{\infty}
\frac{d_n^2+d_{n+1}^2}{(2n+1)^2}\nonumber\\
&=0.3797775164\ldots .
\label{eq:mc-main}
\end{align}
The recurrence implies $d_n\sim A n^{-1/4}$, so the summand decays
as $n^{-5/2}$. This convergent series is our exact analytical expression
for $m_c$. 
We next show that the same value is obtained if we approach the transition $g \to 1$ from the topological phase.
For a separation cutoff $N\geq1$, we define the omitted part of the sum in Eq.~\eqref{eq:main-mseries},
\begin{equation}
T_N(g):=\sum_{n=N}^{\infty}a_n(g)
\end{equation}
that contains correlations between sites separated by at least $2N+1$.
The Fourier integral obeys $|G_d(g)|\leq1/|d|$ for nonzero $d$,
for every $0\leq g\leq1$, and $|D_n(g)|\leq1$.
The first bound follows by integration by parts at $g<1$ and from the
explicit coefficient above at $g=1$. The second is the covariance-minor
bound proved in the Supplemental Material. Combining both results, 
\begin{equation}
0\leq T_N(g)\leq2\sum_{n=N}^{\infty}\frac1{(2n+1)^2}
\leq\frac1{2N-1}.
\label{eq:main-continuity-tail}
\end{equation}
The important point is that the last bound does not depend on $g$.
Using Eq.~\eqref{eq:main-mseries} at $g$ and at $1$ gives
\begin{equation}
|m(g)-m_c|\leq\sum_{n=0}^{N-1}|a_n(g)-a_n(1)|
+\frac2{2N-1}.
\label{eq:main-continuity-error}
\end{equation}
For any requested accuracy, first choose $N$ so that the last term is
small. There are then only a finite number of terms in the first sum.
For each fixed integer $d$, $\varphi_g(k)$ tends to
$\operatorname{sgn}(\cos k)$ at every $k$ except $\pm\pi/2$, and
$|\varphi_g(k)|=1$. Dominated convergence in
Eq.~\eqref{eq:main-phi-definition} therefore gives
$G_d(g)\to G_d(1)$. For fixed $n$, the determinant $D_n$ is a
finite polynomial in these Fourier coefficients, so
$D_n(g)\to D_n(1)$ and consequently $a_n(g)\to a_n(1)$.
Choosing $g$ sufficiently close to one makes the finite sum in
Eq.~\eqref{eq:main-continuity-error} small as well. This proves
$\lim_{g\to1^-}m(g)=m_c$. 
The excellent agreement, see Fig.~\ref{fig:critical}(a), between these results and finite-size DMRG data provides further confirmation of these analytical results.
\subsubsection{Non-differentiability of $m(g)$ at the transition}  
Continuity of $m(g)$ at the transition does not imply differentiability. In order to study the differentiability of $m(g)$ at the transition we evaluate the endpoint difference quotient
$[m(1)-m(1-\epsilon)]/\epsilon$ in the $\epsilon \to 0$ limit. We define
\begin{equation}
 \epsilon=1-g,\qquad
 \Lambda_\epsilon=\epsilon\ln\frac1\epsilon.
 \label{eq:main-Lambda-definition}
\end{equation}
Our starting point is the bulk AF expression
Eqs.~\eqref{eq:main-physical-strings} and \eqref{eq:main-mseries} instead of the weak-coupling series in Eq.~\eqref{eq:weak}. We define
$r_n=2n+1$, $h_n=G_{r_n}(1)=G_{-r_n}(1)
=2(-1)^n/(\pi r_n)$, and $d_n=D_n(1)$ as in
Eq.~\eqref{eq:main-critical-product}. We can now proceed to compute
\begin{align}
 m_c-m(1-\epsilon)
 =\sum_{n=0}^{\infty}\bigl\{&
 G_{r_n}(1-\epsilon)^2D_n(1-\epsilon)^2\nonumber\\
 &+G_{-r_n}(1-\epsilon)^2D_{n+1}(1-\epsilon)^2\nonumber\\
 &-h_n^2(d_n^2+d_{n+1}^2)\bigr\}.
 \label{eq:main-endpoint-AF-start}
\end{align}
We expand the Fourier coefficients $G_d$ about $g=1$, insert that
expansion into the definition of $D_n$, and then evaluate the
large-$n$ remainder before computing the sum. 
First, setting $g=1-\epsilon$ in the Fourier integral
Eq.~\eqref{eq:main-phi-definition} gives
\begin{equation}
 \varphi_{1-\epsilon}(k)=
 \frac{(2-\epsilon)\cos k+i\epsilon\sin k}
 {\sqrt{(2-\epsilon)^2\cos^2k+\epsilon^2\sin^2k}}.
 \label{eq:main-critical-symbol}
\end{equation}
The denominator vanishes at $k=\pm\pi/2$ when $\epsilon=0$.
These neighborhoods determine the nonanalytic change in $G_d$ at the transition.
For example, with $k=\pi/2+q$, the leading imaginary part is
$\epsilon/\sqrt{4q^2+\epsilon^2}$. Its integral over a fixed small
interval $[-q_0,q_0]$ is
\begin{align}
 \int_{-q_0}^{q_0}\frac{\epsilon\,dq}{\sqrt{4q^2+\epsilon^2}}
 &=\epsilon\operatorname{arsinh}\frac{2q_0}{\epsilon}\nonumber\\
 &=\Lambda_\epsilon+O(\epsilon).
 \label{eq:main-origin-log}
\end{align}
Since the real Fourier coefficient is
\begin{align}
 G_d(g)=\int_{-\pi}^{\pi}\frac{dk}{2\pi}\bigl[&
 \operatorname{Re}\varphi_g(k)\cos(dk)\nonumber\\
 &+\operatorname{Im}\varphi_g(k)\sin(dk)\bigr],
 \label{eq:main-real-Fourier}
\end{align}
the two neighborhoods contribute equally after multiplication by
$\sin(dk)$. For each fixed odd integer $d$, the remaining terms
are $O_d(\epsilon)$, and hence
\begin{equation}
 G_d(1-\epsilon)=G_d(1)
 \left[1+\frac d2\Lambda_\epsilon\right]+O_d(\epsilon).
 \label{eq:main-kernel-response}
\end{equation}

Next we consider the determinant from Eq.~\eqref{eq:main-GD}. For
$n\geq1$, we define
\begin{align}
 [Q_n(g)]_{ab}&:=G_{2(a-b)+1}(g),\quad 0\leq a,b<n,\nonumber\\
 D_n(g)&=\det Q_n(g),\qquad Q_n^*:=Q_n(1),\nonumber\\
 J_n&=\operatorname{diag}(0,1,\ldots,n-1).
 \label{eq:main-determinant-matrix}
\end{align}
The coefficient $d/2=a-b+1/2$ in
Eq.~\eqref{eq:main-kernel-response} gives
\begin{align}
 Q_n(1-\epsilon)-Q_n^*
 &=\Lambda_\epsilon\bigl(J_nQ_n^*-Q_n^*J_n+
 \tfrac12Q_n^*\bigr)\nonumber\\
 &\quad+O_n(\epsilon).
 \label{eq:main-determinant-matrix-change}
\end{align}
The critical matrix is invertible because $d_n>0$. Expanding its
determinant gives
$\delta\det Q_n=d_n\Tr[(Q_n^*)^{-1}\delta Q_n]
+O_n(\|\delta Q_n\|^2)$.
Inside the trace, cyclicity cancels the commutator and $Q_n^*/2$
contributes $n/2$. At fixed $n$, the leading matrix change is of order
$\Lambda_\epsilon=\epsilon\ln(1/\epsilon)$. Although
$\Lambda_\epsilon/\epsilon\to\infty$, its square satisfies
$\Lambda_\epsilon^2/\epsilon=\epsilon\ln^2(1/\epsilon)\to0$.
The quadratic determinant remainder is therefore absorbed into
$O_n(\epsilon)$, giving
\begin{equation}
 D_n(1-\epsilon)=d_n
 \left[1+\frac n2\Lambda_\epsilon\right]+O_n(\epsilon).
 \label{eq:main-fixed-index-response}
\end{equation}
For $n=0$, this is simply $D_0=d_0=1$.

Substituting the two expansions into
Eq.~\eqref{eq:main-endpoint-AF-start}, the relative logarithmic
coefficient of its first product is $r_n+n=3n+1$, and that of
the second is $-r_n+(n+1)=-n$. Therefore, at a fixed $n$,
\begin{align}
 \frac{a_n(1-\epsilon)-a_n(1)}{\Lambda_\epsilon}
 &\longrightarrow\ell_n,\nonumber\\
 \ell_n&=\frac4{\pi^2}
 \frac{(3n+1)d_n^2-n d_{n+1}^2}{(2n+1)^2}.
 \label{eq:main-response-term}
\end{align}
We now show that the omitted contributions $n>R$ to the sum are negligible. For that purpose, we define
\begin{equation}
 \mathcal R_R(\epsilon):=
 \sum_{n>R}\frac{a_n(1-\epsilon)-a_n(1)}{\Lambda_\epsilon}.
\end{equation}
The Supplemental Material proves the uniform tail estimate
\begin{equation}
 \limsup_{\epsilon\downarrow0}|\mathcal R_R(\epsilon)|
 \leq C(R+1)^{-1/4},
 \label{eq:main-response-tail}
\end{equation}
where $C$ is independent of $R$. The proof uses the Fourier bound
$|G_d(g)|\leq1/|d|$, the determinant bound
$0\leq D_n(1-\epsilon)-d_n\leq Cn\Lambda_\epsilon$, and the
monotonicity of $D_n(g)$ in the separation. 
The sum  $\sum_{n=0}^R \ell_n$, with $\ell_n$ defined in Eq.~\eqref{eq:main-response-term}, can be evaluated. Taking $\epsilon\downarrow0$ first and then $R\to\infty$
is justified by Eq.~\eqref{eq:main-response-tail}. Since
$d_n=O(n^{-1/4})$, the resulting series for $\ell_n$ converges
as $n^{-3/2}$ which leads to
\begin{align}
 m_c-m(1-\epsilon)
 &=C_{\log}\epsilon\ln(1/\epsilon)\nonumber\\
 &\quad+o\bigl(\epsilon\ln(1/\epsilon)\bigr),
 \label{eq:critical-log}\\
 C_{\log}&=\sum_{n=0}^{\infty}\ell_n\simeq0.59272.\nonumber
\end{align}
The exact definition of $C_{\log}$ is the convergent series above. Its positivity follows from
$0<d_{n+1}\leq d_n$, which makes every $\ell_n$ positive.
Consequently the left endpoint difference quotient
$[m_c-m(1-\epsilon)]/\epsilon$ diverges logarithmically even though
$m(g)\to m_c$. This conclusion does not require differentiating
the remainder or assuming a pointwise asymptotic for $m'(g)$. 
A comparison between this explicit analytical result and the full determinant expression Eq.~\eqref{eq:main-mseries} reveals an excellent agreement which confirms the non-differentiability of $m(g)$ at $g=1$.


\subsection{DMRG and finite-size scaling}\label{sec:dmrg}
In order to test the previous analytical results, we compute the AF using
DMRG~\cite{White1992,Schollwoeck2011}  techniques, which are especially effective
in the topological phase because the ground-state entanglement obeys
an area law. We obtain the ground state with the Julia packages
ITensors and ITensorMPS~\cite{Fishman2022}, evaluate the physical
$C$ and $F$ including their fermionic strings, and insert them into
Eq.~\eqref{eq:AFphysicalCF}. The calculations reach $L=1000$, with
truncation cutoffs $10^{-12}$--$10^{-11}$ and a largest recorded final
bond dimension of $584$. Computation time and bond dimension increase
sharply near $g=1$. The Supplemental Material records the parameters
and convergence diagnostics.

Away from the transition, we test the finite-size form
\begin{align}
 \AF_L(g)&=m(g)L+b(g)+r_L(g),\nonumber\\
 \lim_{L\to\infty}r_L(g)&=0.
 \label{eq:AFscaling-main}
\end{align}
At each coupling we fit the DMRG values by unweighted least squares to
$\AF_L=m_{\rm fit}L+b_{\rm fit}$, varying both coefficients. The
remainder $r_L$ is omitted from the fit. To test the effect of this
omission we repeat the fit after raising the lower size cutoff.
For $L=100,200,\ldots,1000$ at $g=0.125,0.25,0.375,0.5,0.625$,
the fitted slopes agree with Eq.~\eqref{eq:main-mseries} within
$0.23$--$1.44$ parts per million. The fitted constants, shown in
Fig.~\ref{fig:af}(b), are positive and stable when the smallest
sizes are discarded. Independently,
we subtract the full analytical slope from
Eq.~\eqref{eq:main-mseries}, defining
\begin{equation}
 R_L^{\rm DMRG}(g):=\AF_L^{\rm DMRG}(g)-m(g)L.
 \label{eq:main-dmrg-residual}
\end{equation}
If the fitted constant is reliable, this residual should approach
$b(g)$ as $L$ increases. In that case, the analytical prediction in the $g \ll 1$ limit is $R_L^{\rm DMRG}(g)/g^4 = 1$.
The results in the inset of Fig.~\ref{fig:af}(b) show good agreement with this theoretical prediction with some expected deviations as $g$ increases. For instance, even for relatively large values of $g = 0.625$, the deviation from the analytical expression is less than $10\%$. 
At $g=1$, the bulk correlations in Eq.~\eqref{eq:main-AF-GD}
determine $m_c$ but leave a boundary remainder $\mathcal E_L$.
Knowing that $\mathcal E_L/L\to0$ does not fix the constant term.
To evaluate this sub-leading in $L$ term we consider explicitly the open ends of the finite chain.
Wick's theorem expresses the AF in terms of covariance minors, whose
determinants we compute with a Cauchy product formula. This gives the
finite-chain AF in only $O(L^2)$ operations and using $O(L)$ memory (see Supplemental
Material), allowing us to reach $L=128000$. To isolate the
sub-leading contribution we define,
\begin{equation}
 B_L:=\AF_L^{\rm exact}(1)-m_cL.
 \label{eq:main-critical-residual}
\end{equation}
Here $m_c$ is the bulk coefficient in Eq.~\eqref{eq:mc-main}.
For example, the finite-chain formula gives $B_{128000}=-1.01313832$.
For comparison with the DMRG numerical results, we now determine how $B_L$ approaches this large $L$ limit by fitting $L=4000,8000,\ldots,128000$ to
 $b+c/\sqrt L+d/L$ and $b+c/L+d/L^2$ that have the same number of
parameters. The fitting is quite accurate with maximum absolute residuals of $7.3\times10^{-9}$
and $4.0\times10^{-5}$, respectively which clearly favor the former form of finite size corrections. For the former form, $b(1)\simeq-1.01340$ which is already quite close to the exact not extrapolated value  $B_{128000}=-1.01313832$.
We can now proceed to the comparison with numerical results.
At the largest DMRG size, $L=1000$, the AF is
\begin{align}
 \AF_{1000}^{\rm exact}(1)&=378.7671293252,\nonumber\\
 \AF_{1000}^{\rm DMRG}(1)&=378.7672194245.
\end{align}
The agreement is excellent with a relative difference of only
$|\AF^{\rm DMRG}-\AF^{\rm exact}|/\AF^{\rm exact}
=2.38\times10^{-7}$.
Subtracting the same $m_cL$ gives,
$B_{1000}^{\rm exact}=-1.01038712$ and
$B_{1000}^{\rm DMRG}=-1.01029702$ which tests the DMRG result at
$L=1000$.


\begin{figure*}[t]
\includegraphics[width=\textwidth]{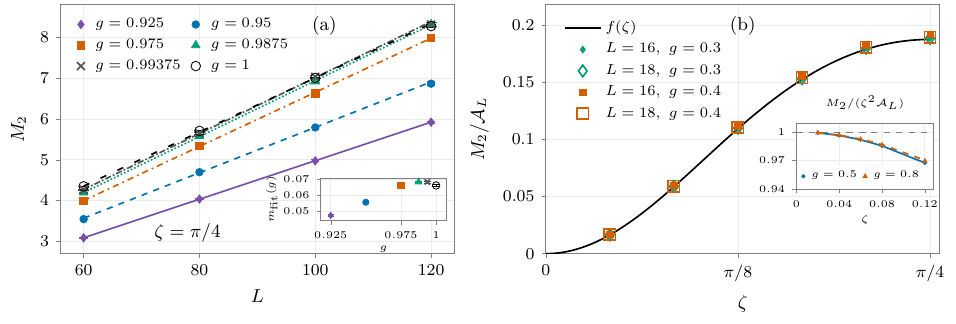}
\caption{(a) Numerical MRE at $\zeta=\pi/4$ for six couplings near
the transition. Points are obtained from the sampled purities; bars
are approximate $95\%$ sampling intervals. Lines show fits to
$M_2=m_{\rm fit}L+b_{\rm fit}$ over $L=60,80,100,120$.
The inset shows the fitted slopes on this common size window.
At $g=1$ the fit has $\chi^2=27.13$ for two degrees of freedom;
the inset alone cannot establish continuity of the thermodynamic slope.
(b) MRE obtained by exact diagonalization as a function of the rotation angle $\zeta$ divided by the perturbative AF
$\mathcal A_L=(L+4)g^4/4$ in Eq.~\eqref{eq:af-finite-weak}.
The solid curve is the analytical prediction $f(\zeta)$ Eq.~(\ref{eq:mre-weak-sweet}).
Green diamonds and orange squares denote $g=0.3$ and $0.4$. Filled and open symbols denote $L=16$ and $18$, respectively.
Inset: MRE obtained by exact diagonalization as a function of $\zeta$. We plot  $M_2/(\zeta^2\mathcal A_L)$ where 
 the AF is obtained from Eq.~\eqref{eq:AFphysicalCF}.
Symbols denote $L=10$ and curves (blue solid and dashed orange) connect the $L=18$ numerical results,
blue circles/solid curve are $g=0.5$, and orange triangles/dashed
curve are $g=0.8$. 
The horizontal dashed line is the small-angle analytical prediction in
Eq.~\eqref{eq:mre-af-curvature}.}
\label{fig:mre}
\end{figure*}

\section{Magic R\'enyi entropy}
\label{sec:mre}
In this final section, in order to confirm whether our previous results for the AF provide a good general description of magic in the system independently of the employed probe, we study now another recently introduced magic indicator, the magic R\'enyi entropy (MRE), termed $M_2$, that describes correlations generated between two identical copies of a state after a Gaussian rotation by an angle $\zeta$ in an internal two-dimensional replica space, that effectively mixes the fermion operators of copy 1 and copy 2 at
each physical site~\cite{Matsuda2026CFT}. More specifically, the MRE for the state $|\psi_g\rangle$ is given by, 
\begin{align}
 U(\zeta)&=\exp\!\left[\zeta\sum_{j=1}^L
 (c_{j,2}^{\dagger}c_{j,1}-c_{j,1}^{\dagger}c_{j,2})\right],\nonumber\\
 |\Phi_g\rangle&=U(\zeta)|\psi_g\rangle^{\otimes2},\qquad
 \widetilde\rho_1=\Tr_{\mathcal H_2}|\Phi_g\rangle\langle\Phi_g|,\nonumber\\
 M_2(L,g;\zeta)&=-\log\Tr_{\mathcal H_1}\widetilde\rho_1^2.
 \label{eq:mre-definition}
\end{align}
where $U(\zeta)$ is the fermionic Gaussian
unitary that transforms
Majorana operators linearly and maps Gaussian states to Gaussian states.
In our case, it rotates the two copies of each physical
mode.
$\mathcal H_1$ and $\mathcal H_2$ are the Fock spaces of the two
copies. To make the partial trace explicit, expand
$|\Phi_g\rangle=\sum_{x,y}\Phi_{xy}|x\rangle_1|y\rangle_2$,
where $x,y$ label occupation configurations, with a fixed ordering of
all copy-1 modes followed by all copy-2 modes. Then
\begin{equation}
 (\widetilde\rho_1)_{xx'}=\sum_y\Phi_{xy}\Phi_{x'y}^*,\qquad
 p_L=\sum_{x,x'}|(\widetilde\rho_1)_{xx'}|^2.
 \label{eq:mre-partial-trace-elements}
\end{equation}
The sum over $y$ removes the copy-2 index. The remaining indices
$x,x'$ specify the reduced density matrix of copy 1. The trace of its square
is the purity $p_L$, namely, the purity of the copy 1 of $|\psi_g\rangle$ after rotation and tracing out copy $2$, and $M_2=-\log p_L$.
Fermion operators in distinct copies anticommute, and logarithms are
natural. The rotation acts on the original fermion modes, so the
nonlinear transformation that solves the Hamiltonian does not make
its MRE vanish.

\subsection{Analytical MRE in the small-angle limit and relation to AF}
Our first task is to obtain an analytical expression for the MRE in the $\zeta \ll 1$ limit. 
The purity that defines the MRE is given by
\begin{align}
 p_L(g,\zeta)&=\Tr_1\!\left\{
   \left[\Tr_2\!\left(U(\zeta)(P_g\otimes P_g)
       U^\dagger(\zeta)\right)\right]^2\right\},
 \nonumber\\
 M_2(L,g;\zeta)&=-\log p_L(g,\zeta).
 \label{eq:mre-purity-start}
\end{align}
with $P_g=|\psi_g\rangle\langle\psi_g|$ and $|\psi_g\rangle$ the topological ground state that we are interested in. 
The square in the first line is taken after the partial trace but before
the final trace. At $\zeta=0$ the two copies are uncorrelated and
$p_L=1$. We first calculate the leading change in purity employing $\zeta$ as an expansion parameter keeping $|\psi_g\rangle$, $g$, and $L$ fixed.

We set $|\Psi\rangle=|\psi_g\rangle\otimes|\psi_g\rangle$ and
$P=|\psi_g\rangle\langle\psi_g|$. For copy $r=1,2$, we define
\begin{align}
 \gamma_{2j-1,r}&=c_{j,r}+c_{j,r}^\dagger,\nonumber\\
 \gamma_{2j,r}&=i(c_{j,r}^\dagger-c_{j,r}),\qquad 1\leq j\leq L
 \label{eq:mre-replica-Majoranas}
\end{align}
where the Majoranas obey $\{\gamma_{a,r},\gamma_{b,s}\}=2\delta_{ab}\delta_{rs}$.
Expanding these definitions, and using the anticommutation of the copies
we rewrite the generator in Eq.~\eqref{eq:mre-definition} as
\begin{align}
 U(\zeta)&=e^{\zeta Q},\nonumber\\
 Q&=\sum_j(c_{j,2}^\dagger c_{j,1}-c_{j,1}^\dagger c_{j,2})
 =-\tfrac12\sum_{a=1}^{2L}\gamma_{a,1}\gamma_{a,2},\nonumber\\
 Q^\dagger&=-Q.
 \label{eq:mre-generator}
\end{align}
We now perform a small-angle expansion:

\begin{align}
 U(\zeta)|\Psi\rangle
 &=|\Psi\rangle+\zeta|\eta\rangle+\zeta^2|\chi\rangle
       +O_L(\zeta^3),\nonumber\\
 |\eta\rangle&:=Q|\Psi\rangle,
 \qquad |\chi\rangle:=\tfrac12Q^2|\Psi\rangle.
 \label{eq:mre-state-angle-expansion}
\end{align}
Each term in $|\eta\rangle$ changes the parity of both copies.
Because $|\psi_g\rangle$ has definite parity, this implies
$(P\otimes I)|\eta\rangle=(I\otimes P)|\eta\rangle=0$.
Consequently the first-order partial trace vanishes. Inserting this
state expansion in
Eq.~\eqref{eq:mre-purity-start} gives
\begin{align}
 \widetilde\rho_1&=P+\zeta^2\rho_1^{[2]}+O_L(\zeta^3),\nonumber\\
 \rho_1^{[2]}&=\Tr_2\bigl(|\eta\rangle\langle\eta|
       +|\chi\rangle\langle\Psi|+|\Psi\rangle\langle\chi|\bigr),
 \nonumber\\
 p_L&=1+2\zeta^2\Tr_1(P\rho_1^{[2]})+O_L(\zeta^4).
 \label{eq:mre-reduced-expansion}
\end{align}
The state $|\eta\rangle$ has the opposite parity to $|\psi_g\rangle$
in copy 1. Its projection onto the original copy-1 state therefore vanishes,
which gives
\begin{equation}
 \Tr_1\!\left[P\,\Tr_2(|\eta\rangle\langle\eta|)\right]
 =\langle\eta|(P\otimes I)|\eta\rangle=0.
 \label{eq:mre-eta-projection}
\end{equation}
The other two terms give
$2\operatorname{Re}\langle\Psi|\chi\rangle
=\langle\Psi|Q^2|\Psi\rangle=-\|\eta\|^2$.

We also used that $p_L(g,-\zeta)=p_L(g,\zeta)$, so its expansion
contains no odd powers of $\zeta$. To see this explicitly, let
$\mathcal P_1=(-1)^{N_1}$ multiply each occupation state of copy 1
by $+1$ or $-1$ according to whether its particle number is even or
odd. It changes the sign of every $\gamma_{a,1}$ and hence of $Q$,
while leaving copy 2 unchanged. Therefore
$U(-\zeta)=\mathcal P_1U(\zeta)\mathcal P_1$.
The initial state has definite parity in copy 1, so the rightmost
$\mathcal P_1$ only supplies an overall sign. After tracing out copy 2,
\begin{equation}
 \widetilde\rho_1(-\zeta)
 =\mathcal P_1\widetilde\rho_1(\zeta)\mathcal P_1.
 \label{eq:mre-angle-parity}
\end{equation}
Using $\mathcal P_1^2=I$, the trace of the squared matrix is the same
at both angles. This justifies that the remainder in 
Eq.~\eqref{eq:mre-reduced-expansion} is $O_L(\zeta^4)$.

It remains to find an explicit expression for $\|\eta\|^2$. From its definition, 
\begin{align}
	\|\eta\|^2&=-\langle\Psi|Q^2|\Psi\rangle
	=\tfrac14\sum_{a,b}\langle\gamma_a\gamma_b\rangle^2.
	\label{eq:mre-generator-norm}
\end{align} 

Interestingly, the AF is also expressed as a two point correlation of Majoranas. 
More specifically, $\langle\gamma_a\gamma_b\rangle=\delta_{ab}-i\Gamma_{ab}$ with 
$\Gamma_{ab}=\frac i2\langle\psi_g|[\gamma_a,\gamma_b]|\psi_g\rangle$ and $\{\gamma_a,\gamma_b\}=2\delta_{ab}$. Therefore,  
$\|\eta\|^2=\frac{2L-\|\Gamma\|_F^2}{4}=\frac{\AF_L(g)}2$ and therefore 
 the MRE is related to the AF in this limit by
\begin{align}
 p_L(g,\zeta)&=1-\AF_L(g)\zeta^2+O_L(\zeta^4),\nonumber\\
 M_2(L,g;\zeta)&=\AF_L(g)\zeta^2+O_L(\zeta^4).
 \label{eq:mre-af-curvature}
\end{align}
We note that we are not assuming small $g$ but only small $\zeta \ll 1$. In this limit, MRE and the AF are qualitatively similar. It is important to stress that the range of $\zeta$'s for which this expression is valid will depend on $L$. We can only say that for a fixed $L$, we can find an interval of sufficiently small angles where $M_2(L,g;\zeta)\approx \AF_L(g)\zeta^2$.

\subsubsection{MRE at weak coupling $g \ll1 $ and arbitrary rotation angle}
We now expand $p_L$ in Eq.~\eqref{eq:mre-purity-start} in
$g\ll1$ at fixed $L$, keeping the rotation angle $\zeta$ arbitrary. We use the
physical ground state Eq.~(\ref{eq:af-RS-state}) constructed by perturbation theory in
Sec.~\ref{sec:af-finite-weak} and also the unitary operator $S_g^\dagger$ in Eq.~(\ref{eq:af-Gaussian-S}), which removes Gaussian corrections to the ground state.
It is straightforward to show that
applying $S_g^\dagger$ to both copies leaves $p_L$ unchanged. 
For $I=\{i_1<i_2<i_3<i_4\}\subset\{0,\ldots,L-1\}$, recall the
normalized state
\begin{equation}
 |I\rangle:=q_{i_1}^\dagger q_{i_2}^\dagger q_{i_3}^\dagger q_{i_4}^\dagger|\Omega\rangle,
 \label{eq:mre-four-mode-state}
\end{equation}
where the $q$ modes are defined in Eq.~\eqref{eq:mre-dimers}, including
$q_0$. Thus $|I,\Omega\rangle=|I\rangle_1\otimes|\Omega\rangle_2$.
Eq. ~\eqref{eq:mre-fourqp} gives the two-copy state,
\begin{align}
 |\bar\psi_g,\bar\psi_g\rangle
  =|\Omega,\Omega\rangle
  +\sum_{|I|=4}\kappa_I
      \bigl(|I,\Omega\rangle+|\Omega,I\rangle\bigr)
  +O_L(g^3).
 \label{eq:mre-two-copy-weak-state}
\end{align}
Here $|I,\Omega\rangle$ has the four $q$ modes in $I$ occupied in
copy 1 and no excitations in copy 2; $|\Omega,I\rangle$ has the
opposite occupations. The product vacuum is invariant under $U$.
Writing $c_\zeta=\cos\zeta$ and $s_\zeta=\sin\zeta$, the creation
operators transform as
\begin{align}
 Uq_{i,1}^\dagger U^\dagger
    &=c_\zeta q_{i,1}^\dagger+s_\zeta q_{i,2}^\dagger,\nonumber\\
 Uq_{i,2}^\dagger U^\dagger
    &=-s_\zeta q_{i,1}^\dagger+c_\zeta q_{i,2}^\dagger.
 \label{eq:mre-qp-rotation}
\end{align}
To apply this rotation explicitly, let $S\subset I$ be the excited
modes with a certain set of quantum numbers, termed {\it labels} in the following, placed in copy 2. The notation $I\setminus S$ means all
labels in $I$ that are not in $S$. The associated modes are placed in copy $1$.
For example, if $I=\{i_1,i_2,i_3,i_4\}$ and $S=\{i_3,i_4\}$,
then $I\setminus S=\{i_1,i_2\}$. The corresponding normalized state is
\begin{equation}
 |I\setminus S,S\rangle=
 \left(\prod_{i\in I\setminus S}^{\uparrow}q_{i,1}^\dagger\right)
 \left(\prod_{j\in S}^{\uparrow}q_{j,2}^\dagger\right)
 |\Omega,\Omega\rangle.
 \label{eq:mre-subset-state}
\end{equation}
The arrows specify increasing label order, with all copy-1
operators placed before copy-2 operators. Expanding the products
using Eq.~\eqref{eq:mre-qp-rotation} now gives the rotated state
\begin{align}
 |\Phi_g(\zeta)\rangle
 &=|\Omega,\Omega\rangle\nonumber\\
 &\quad+\sum_I\kappa_I\sum_{S\subset I}
       \epsilon_{I,S}u_{|S|}|I\setminus S,S\rangle+O_L(g^3),
 \nonumber\\
 u_k&=c_\zeta^{4-k}s_\zeta^k+(-s_\zeta)^{4-k}c_\zeta^k.
 \label{eq:mre-allocation-amplitude}
\end{align}
The common fermionic ordering sign is
$\epsilon_{I,S}=(-1)^{\#\{(i,j):i\in S,\ j\in I\setminus S,\ i<j\}}$.
The two terms in $u_k$ come from $|I,\Omega\rangle$ and
$|\Omega,I\rangle$, respectively. For example, for
$I=\{i_1,i_2,i_3,i_4\}$ and $S=\{i_3,i_4\}$, both input terms
produce the state with $i_1,i_2$ in copy 1 and $i_3,i_4$ in copy 2.
Each contributes $c_\zeta^2s_\zeta^2$, giving
$u_2=2c_\zeta^2s_\zeta^2$. There are $\binom42=6$ states like this.

The part of this state that excites both copies, and therefore potentially contributes to the MRE, is
\begin{equation}
 |v_\zeta\rangle:=\sum_I\kappa_I
       \sum_{\varnothing\ne S\subsetneq I}
       \epsilon_{I,S}u_{|S|}|I\setminus S,S\rangle.
 \label{eq:mre-both-excited}
\end{equation}
Specifying the occupied modes in both copies determines $I$ and $S$
uniquely. Different choices of $I,S$ therefore differ in the occupation
of at least one mode. Such occupation states are orthogonal, so their
amplitudes contribute separately when we compute the squared norm.
Its squared norm is consequently
\begin{align}
 \nu:=\langle v_\zeta|v_\zeta\rangle
 &=w\sum_{k=1}^3\binom4k|u_k|^2\nonumber\\
 &=w\bigl[8c_\zeta^2s_\zeta^2(c_\zeta^2-s_\zeta^2)^2
                    +24c_\zeta^4s_\zeta^4\bigr].
 \label{eq:mre-mixed-probability}
\end{align}
Here $u_1=-u_3=c_\zeta s_\zeta(c_\zeta^2-s_\zeta^2)$ and
$u_2=2c_\zeta^2s_\zeta^2$ account for the multiplicities $4,4,6$.

To see why this norm determines the leading change in $p_L$, and therefore MRE, we first combine the
$k=0,4$ terms into the normalized one-copy state
\begin{equation}
 |\omega_\zeta\rangle=
 \frac{|\Omega\rangle+u_0\sum_I\kappa_I|I\rangle}
      {\sqrt{1+u_0^2w}},\qquad u_0=u_4=c_\zeta^4+s_\zeta^4.
 \label{eq:mre-single-copy-state}
\end{equation}
Through order $g^2$ in the state, the $k=0,4$ terms are thus absorbed
into $|\omega_\zeta,\omega_\zeta\rangle$. Their deviation from that
product first affects $p_L$ beyond order $g^4$.
In contrast, $|v_\zeta\rangle$
has one, two, or three excitations in each copy and is orthogonal to
$|\omega_\zeta\rangle$ in each copy. The normalization Eq.~(\ref{eq:mre-mixed-probability}) therefore gives
the dominant eigenvalue of the reduced density matrix as $1-\nu$
through order $g^4$. The remaining eigenvalues have total weight
$\nu$ and contribute only beyond this order to $p_L$. Terms
omitted from the state expansion can first change this result at
order $g^5$. Putting these results together, 
\begin{align}
 p_L(g,\zeta)&=1-2\nu+O_L(g^5),\nonumber\\
 M_2(L,g;\zeta)&=2\nu+O_L(g^5)=16w f(\zeta)+O_L(g^5),\nonumber\\
 f(\zeta)&=\frac{\sin^2(2\zeta)}4-
                    \frac{\sin^4(2\zeta)}{16}.
 \label{eq:mre-fourqp-factor}
\end{align}
where in the second line we have expanded, at fixed angle, the logarithm defining the MRE to first non-trivial order in $g$.  Employing 
$w=(L+4)g^4/64$ from the previous perturbative ground-state calculation  Eq.~(\ref{eq:af-fourqp-weight}) yields
\begin{equation}
 M_2(L,g;\zeta)=f(\zeta)\frac{L+4}{4}g^4+O_L(g^5)
 \label{eq:mre-weak-sweet}
\end{equation}
for any even $L\ge6$ in the chosen parity sector. At $\zeta=\pi/4$,
$f=3/16$, while $f(\zeta)=\zeta^2-7\zeta^4/3+O(\zeta^6)$ near
zero, agreeing with Eq.~\eqref{eq:mre-af-curvature} where both
expansions apply.
The same calculation scheme applies to the leading
two-particle--two-hole correction in the $t$--$V$ chain. As in the AF calculation, a non-zero amplitude starts at order $g$ rather than $g^2$ so the leading correction is quadratic rather than quartic as in the Kitaev chain. Therefore, the calculation of the MRE further confirms that topology suppresses magic though not completely as the MRE is still linear in $L$.  

\subsection{Numerical MRE near the transition}
Figure~\ref{fig:mre}(a) uses two-site DMRG and matrix product state
sampling~\cite{Matsuda2026Sampling}. The complete sampling procedure and
the fit of $M_2(L)\simeq m_{\rm fit}L+b$ in purity space are given in
Sec.~S5 of the Supplemental Material.

For the size dependence at $\zeta=\pi/4$, we use
$L=60,80,100,120$ at $g=0.925,0.95,0.975,0.9875,0.99375,1$.
At $g=1$,
independent repeats at all four sizes with a tighter DMRG truncation
error (about $10^{-12}$ rather than $10^{-11}$) agree with the earlier
purities (joint $\chi^2=2.67$ for four degrees of freedom).
At $L=80$, combining the two new million-sample runs with the previous
three million samples gives $M_2=5.7073\pm0.0072$ (one standard error).
Figure~\ref{fig:mre}(a) shows approximately extensive growth throughout
this size range. The inset uses the same four sizes at each coupling.
At $g=1$, this fit gives $m_{\rm fit}=0.06628\pm0.00020$ but leaves
residuals larger than expected from sampling errors
($\chi^2=27.13$ for two degrees of freedom). Omitting $L=60$ gives
$0.06437\pm0.00042$ ($\chi^2=0.93$ for one degree of freedom).
The four-size fits also leave significant residuals at $g=0.95$ and
$0.99375$ ($\chi^2=9.87$ and $8.62$, respectively, for two degrees of
freedom). These fits resolve size dependence in the slope estimates
but do not determine the form of the subleading correction.
Over $L=100$--$120$, the slopes are $0.06418\pm0.00157$ at
$g=0.99375$ and $0.06347\pm0.00102$ at $g=1$: the difference is
$0.38$ combined standard errors. These data are compatible with left
continuity but do not establish it in the thermodynamic limit.
We stress that these fitted slopes remain far below the Haar value
$\log(16/9)\simeq0.575$~\cite{Hoshino2026Bound}.

In Fig.~\ref{fig:mre}(b), we compare the $g\ll1$ analytical prediction
Eq.~\eqref{eq:mre-weak-sweet} with the numerical MRE obtained from exact diagonalization of the ground state $|\psi_g\rangle$, up to $L = 18$,  combined with exact replica
contraction. For $g=0.3,0.4$, we choose six angles
$\zeta=j\pi/24$, $j=1,\ldots,6$.
Here the normalization uses the perturbative AF,
$\mathcal A_L=(L+4)g^4/4$. The analytical angular dependence in
Eq.~\eqref{eq:mre-weak-sweet} provides a very good description of
the numerical results. Across both sizes and all six angles, relative
deviations are $0.50$--$0.74\%$ for $g=0.3$ and
$0.82$--$2.19\%$ for $g=0.4$. 

Finally, we test the analytical relation
$M_2/(\zeta^2\AF_L)\to1$ Eq.~(\ref{eq:mre-af-curvature}) in the small-angle limit $\zeta\ll1$, see results depicted in the inset of Fig.~\ref{fig:mre}(b), employing
the full numerical AF obtained from Eq.~\eqref{eq:AFphysicalCF}.
Numerically, the MRE is again computed by exact diagonalization, up to $L = 18$, and replica contraction for different angles $\zeta$.
The agreement with the small-angle prediction is excellent:
at the new smallest angle $\zeta=0.02$, the ratio is approximately
$0.99908$ for $g=0.5$ and $0.99914$--$0.99919$ for $g=0.8$.
At $\zeta=0.12$, the normalized ratios for different sizes span
$0.967615$--$0.967677$ for $g=0.5$ and
$0.969642$--$0.971117$ for $g=0.8$, a discrepancy of about $3\%$
consistent with corrections beyond the leading small-angle expression.

\section{Conclusions}
We have studied quantum magic by calculating the AF and the MRE in topological states of the one-dimensional interacting Kitaev chain. In the topological region $(g < 1)$, we have shown that, in the perturbative region $g \ll 1$, magic is strongly suppressed with respect to the $t$--$V$ model, the non-topological analogue of the Kitaev chain, because in the former the leading in $L$ correction is proportional $g^4$ while in the latter goes as $g^2$. At equal $g$, the ratio of the $t$--$V$ to the Kitaev AF slope decreases as $g$ increases, but is still about $13$ at $g=1/2$, where the $t$--$V$ chain becomes critical.   
However, magic is still abundant in the sense that the leading in $L$ contribution to both the AF and the MRE is linear. For the AF, this is an analytic result while for the MRE, the obtained analytical results are valid for a fixed $L$ and sufficiently small $\zeta$ or, still for a fixed $L$, for a sufficiently weak interaction $g$. Numerical results using DMRG and exact diagonalization support these findings for any value of the parameters within the range of sizes we can explore.

More specifically, the mentioned suppression occurs because the slope $m(g)$ of this linear in $L$ term lacks the leading $g^2$ term that is present in the non-topological case. For the AF, our analytical expression gives an AF slope that increases over the couplings investigated while for the MRE we can only establish this result analytically in the weak coupling limit. Numerical results around the transition are consistent with continuity and monotonicity of $m(g)$ but larger sizes and  statistics are required to confirm it. At the topological transition $g=1$, the Kitaev AF slope $m(1)\simeq0.380$ remains well below the Haar value $m=1$. For the AF, we show analytically that at $g  = 1$ it is still linear with the system size with a slope which is (left) continuous in $g$ but not differentiable. This is in stark contrast with the half-chain entanglement entropy, which saturates with system size (area law) in the topological phase while it grows logarithmically at the transition. In the perturbative $g \ll 1$ region, we show analytically that the subleading contribution is constant, with a quartic dependence on $g$. Numerical results not only confirm this prediction but also indicate the perturbative prediction holds well until relatively close to the transition at $g=1$. This is also very different from the Haar's state prediction or that corresponding to quantum chaotic states where the subleding correction decreases exponentially with system size.  Analytical results for the MRE, for $g \ll 1$ and any $\zeta$ or for any $g$ and $\zeta \ll 1$ are consistent with those of the AF.  Exact diagonalization tests these perturbative predictions. Near $g=1$ at $\zeta=\pi/4$, where neither expansion applies, DMRG with MPS sampling~\cite{Matsuda2026Sampling} shows approximately linear in $L$ growth over the measured sizes. Natural extensions of this work include the impact of long-range hopping interactions on magic and a fully analytical calculation of the MRE in both the topological and non-topological cases which would shed light on the interplay between interactions and magic in low dimensional systems.\\
 
{\it AI Use Disclosure:}
This work was developed through an iterative collaboration between the author and an OpenAI AI agent accessed through ChatGPT [Astra 6.0, and marginally Astra 6.2]. The author conceived the project, defined the physical questions, models and comparisons, directed the research, and performed the large-scale numerical simulations. The agent contributed substantially to the analytical derivations; developed and revised the simulation and analysis codes; performed small-system benchmarks; analyzed numerical data and prepared figures; and drafted technical sections and supplemental material. The author critically examined the derivations, assessed numerical convergence and comparisons with analytical predictions, wrote the abstract, introduction and conclusions, and substantially revised the rest of sections and the supplemental information. The results and their interpretation were refined through repeated discussion, testing and revision. The author made the final scientific and editorial decisions and takes full responsibility for the accuracy, integrity and content of the manuscript. Upon request, the AI agent wrote this AI use disclosure. The author only made very minor corrections to it. 
\acknowledgments
A. M. G. G. thanks Yin Can and Yihang Xiao for many interesting and illuminating discussions. I was partially supported by the National Science Foundation of China (NSFC), Individual Grant No.~12374138.

\bibliography{references}
\onecolumngrid
\clearpage
\setcounter{secnumdepth}{2}
\setcounter{section}{0}
\setcounter{subsection}{0}
\setcounter{equation}{0}
\setcounter{figure}{0}
\setcounter{table}{0}
\renewcommand{\thesection}{S\arabic{section}}
\renewcommand{\thesubsection}{\thesection.\arabic{subsection}}
\renewcommand{\theequation}{S\arabic{equation}}
\renewcommand{\thefigure}{S\arabic{figure}}
\renewcommand{\thetable}{S\arabic{table}}
\renewcommand{\theHsection}{supp.\arabic{section}}
\renewcommand{\theHsubsection}{supp.\arabic{section}.\arabic{subsection}}
\renewcommand{\theHequation}{supp.\arabic{equation}}
\renewcommand{\theHfigure}{supp.\arabic{figure}}
\renewcommand{\theHtable}{supp.\arabic{table}}
\setlength{\emergencystretch}{2em}
\fontsize{11}{13.2}\selectfont
\begin{center}
{\large\bfseries Supplemental Material}\\[0.5em]
{\large Topology suppresses but does not destroy quantum magic}
\end{center}
\vspace{1em}
\ifshowrevisions
  \color{revisiongreen}
  \hypersetup{linkcolor=revisiongreen,citecolor=revisiongreen,urlcolor=revisiongreen}
\fi
This supplemental material is organized as follows:
Sections~\ref{sn:map} and \ref{sn:crit} give the determinant construction and the bounds needed at the transition.
Section~\ref{sn:pert} derives the leading weak-interaction coefficients and the Kitaev-chain constant term; for numerical implementation,
see Sec.~\ref{sn:num} (AF and exact diagonalization) or Sec.~\ref{sn:sampling} (MRE sampling).
Definitions needed in the calculations are repeated below using the conventions of the main text. 
Equation numbers without an S prefix refer to the main paper. References cited in this supplement are included in the bibliography immediately preceding it.
\section{From physical two-point functions to the analytical AF slope}
\label{sn:map}
We derive the finite-chain formula underlying main-text
Eqs.~(\mref{eq:main-two-determinants})--(\mref{eq:main-mseries}).
The Hamiltonian is main-text Eq.~(\mref{eq:H}), with open ends,
$\Delta=t>0$, $\mu=0$, $0\le g=V/(4t)\le1$, and an even number $L$ of sites.
We use its absolute ground state; the comparison with the even physical-parity
DMRG states at the transition uses $L=0\pmod4$.
Our starting observable is main-text Eq.~(\mref{eq:AFphysicalCF}),
\begin{equation}
 \begin{gathered}
 \AF_L=4\left[\Tr C-\sum_{i,j=1}^{L}|C_{ij}|^2
                         -\sum_{i,j=1}^{L}|F_{ij}|^2\right],\\
 C_{ij}=\langle c_i^\dagger c_j\rangle,
 \qquad F_{ij}=\langle c_i c_j\rangle .
 \end{gathered}
 \label{sn:map-AF-start}
\end{equation}
The expectation values refer to a normalized ground state. It can be chosen
real in the occupation basis, so $C$ and $F$ are real. The two transformations
below make the Hamiltonian quadratic and turn the physical correlations
in Eq.~\eqref{sn:map-AF-start} into products of auxiliary Majorana operators.

\paragraph{Mapping the physical correlations.}
Let $X_j,Y_j,Z_j$ be Pauli matrices, with $Z_j=1-2c_j^\dagger c_j$.
The first Jordan--Wigner transformation writes the physical Majoranas of
main-text Eq.~(\mref{eq:main-physical-Majoranas}) as
$A_j=(\prod_{k<j}Z_k)X_j$ and $B_j=(\prod_{k<j}Z_k)Y_j$.
It gives $H/t=\sum_{j=1}^{L-1}(-X_jX_{j+1}+gZ_jZ_{j+1})$.
Introduce new Pauli matrices by
\begin{equation}
 (X_j,Y_j,Z_j)=(\tau_j^x,-\eta_j\tau_j^z,\eta_j\tau_j^y),
 \qquad \eta_j=(-1)^j .
\end{equation}
This spin rotation gives
$H/t=-\sum_{j=1}^{L-1}(\tau_j^x\tau_{j+1}^x+
 g\tau_j^y\tau_{j+1}^y)$~\cite{miao2017,Lieb1961}.
For $j=i+r$, $r>0$, define the two spin expectation values
\begin{equation}
 S_h(i,j)=\left\langle\tau_i^h
     \left(\prod_{i<k<j}\tau_k^y\right)\tau_j^h\right\rangle,
 \qquad h=x,z .
\end{equation}
The Jordan--Wigner factors to the left of $i$ occur twice and cancel.
The remaining products give
$\mathrm iB_iA_j=-X_i(\prod_{i<k<j}Z_k)X_j$ and
$\mathrm iA_iB_j=Y_i(\prod_{i<k<j}Z_k)Y_j$.
Inserting the spin rotation and the identities in main-text
Eq.~(\mref{eq:main-two-bilinears}) yields
\begin{align}
 2(F_{ij}-C_{ij})&=-\left(\prod_{i<k<j}\eta_k\right)S_x(i,j),\nonumber\\
 2(C_{ij}+F_{ij})&=\left(\prod_{i\le k\le j}\eta_k\right)S_z(i,j).
 \label{sn:map-signs}
\end{align}
The transformed Hamiltonian commutes with $\mathcal P_{\rm a}=\prod_k\tau_k^z$.
We choose its ground state to be an eigenstate of this symmetry.
For even $r$, each product defining $S_x$ or $S_z$ changes sign under
$\mathcal P_{\rm a}$ and hence has zero expectation value.
The same is true of $\tau_i^y$, so
$\langle Z_i\rangle=\eta_i\langle\tau_i^y\rangle=0$ and $C_{ii}=1/2$.
Here $\mathcal P_{\rm a}$ is the parity of the auxiliary fermions introduced
next; the physical parity is $\prod_j Z_j=\prod_j\eta_j\tau_j^y$.
Using $F_{ii}=0$, $C_{ji}=C_{ij}$, and $F_{ji}=-F_{ij}$ in
Eq.~\eqref{sn:map-AF-start}, we therefore obtain
\begin{equation}
 \AF_L=L-\sum_{\substack{1\le i<j\le L\\j-i\ {\rm odd}}}
                 \left[S_x(i,j)^2+S_z(i,j)^2\right].
 \label{sn:map-AF-strings}
\end{equation}
Thus the required calculation reduces to these two spin products.

\paragraph{Auxiliary two-point functions for a finite open chain.}
The second Jordan--Wigner transformation defines
$a_j=(\prod_{k<j}\tau_k^z)\tau_j^x$ and
$b_j=(\prod_{k<j}\tau_k^z)\tau_j^y$. They obey
$\{a_u,a_v\}=\{b_u,b_v\}=2\delta_{uv}$ and $\{a_u,b_v\}=0$.
The Hamiltonian becomes
\begin{equation}
 H_{\rm a}=-\mathrm i t\sum_{u,v=1}^{L}a_uT_{uv}b_v,
 \qquad T_{uv}=\delta_{u,v+1}+g\delta_{u,v-1} .
 \label{sn:map-T}
\end{equation}
A real singular-value decomposition is $T=U\Sigma V^{\mathsf T}$,
where $U,V$ are orthogonal and $\Sigma_{\ell\ell}=s_\ell\ge0$.
With $\alpha_\ell=\sum_uU_{u\ell}a_u$ and
$\beta_\ell=\sum_vV_{v\ell}b_v$ this gives
$H_{\rm a}=-t\sum_\ell s_\ell(\mathrm i\alpha_\ell\beta_\ell)$.
Each operator $\mathrm i\alpha_\ell\beta_\ell$ has eigenvalues $\pm1$,
so its lowest energy, $-ts_\ell$, is obtained by choosing $+1$.
The ground-state contractions are consequently
\begin{equation}
 G^{(L)}_{uv}:=\langle\mathrm i a_u b_v\rangle
    =\sum_\ell U_{u\ell}V_{v\ell},\qquad
 \langle a_u a_v\rangle=\langle b_u b_v\rangle=\delta_{uv} .
 \label{sn:map-G-finite}
\end{equation}
This explicitly defines the finite-chain auxiliary Green matrix.
For even $L$ and $g>0$, all $s_\ell$ are nonzero, so equivalently
$G^{(L)}=UV^{\mathsf T}=T(T^{\mathsf T}T)^{-1/2}$.
At $g=0$, $a_1$ and $b_L$ form a zero-energy fermion whose occupation is
not fixed by energy minimization. We fix it by continuing the ground state
from $g>0$, namely $G^{(L)}(0)=\lim_{g\downarrow0}G^{(L)}(g)$.
This specifies the degenerate endpoint state used in this section.
In particular, $G^{(L)}$ remains orthogonal.
Conjugation of $T$ by $\operatorname{diag}((-1)^j)$ changes $T$ to $-T$;
the same relation follows for $G^{(L)}$ and implies
$G^{(L)}_{uv}=0$ when $u-v$ is even.

For an odd separation $r=2n+1$, substitute $\tau_j^z=-\mathrm i a_jb_j$
and the second Jordan--Wigner definitions into the spin products.
Keeping the physical site origin $i$ explicitly gives
\begin{align}
 S_x(i,i+r)&=\left\langle-\mathrm i b_i
   \prod_{s=1}^{n}(\mathrm i b_{i+2s-1}a_{i+2s})a_{i+r}\right\rangle,
 \nonumber\\
 S_z(i,i+r)&=\left\langle(-\mathrm i a_ib_i)
   \prod_{s=1}^{n}(\mathrm i a_{i+2s-1}b_{i+2s})
   (-\mathrm i a_{i+r}b_{i+r})\right\rangle .
 \label{sn:map-strings}
\end{align}
Products are ordered from left to right in increasing $s$.
The auxiliary ground state is Gaussian, so Wick's theorem applies.
Contractions between different $a$ operators or different $b$ operators
vanish by Eq.~\eqref{sn:map-G-finite}; the remaining sum over pairings is
a determinant of mixed contractions. In the first line,
$a_{i+r}$ can contract only with $b_i$: every other $b$ in that product
is an even distance from $a_{i+r}$. Similarly, in the second line,
$a_i$ can contract only with $b_{i+r}$.
Define the remaining determinants by
\begin{equation}
 D_{i,n}^{(L)}=
 \det[G^{(L)}_{i+2a+1,i+2b}]_{a,b=0}^{n-1},
 \qquad D_{i,0}^{(L)}=1 .
 \label{sn:map-D-finite}
\end{equation}
Expanding the Wick determinant along each forced endpoint contraction,
and squaring to remove signs from the operator ordering, gives
\begin{align}
 S_x(i,i+r)^2&=(G^{(L)}_{i+r,i}D^{(L)}_{i+1,n})^2,\nonumber\\
 S_z(i,i+r)^2&=(G^{(L)}_{i,i+r}D^{(L)}_{i,n+1})^2 .
 \label{sn:map-finite}
\end{align}
Together, Eqs.~\eqref{sn:map-AF-strings} and \eqref{sn:map-finite}
are an explicit finite-$L$ formula for the AF of the original fermions.
All Wick contractions are evaluated in the auxiliary quadratic model;
Eq.~\eqref{sn:map-signs} supplies their connection to the physical $C$ and $F$.

\paragraph{Why infinite-chain correlations give the leading term in $L$.}
For the infinite chain, the Fourier transform of $T$ is
$t_g(k)=e^{\mathrm ik}+g e^{-\mathrm ik}$.
Applying the same ground-state occupation rule at each momentum gives
\begin{equation}
 \varphi_g(k)=\frac{t_g(k)}{|t_g(k)|},\qquad
 G_d(g)=\int_{-\pi}^{\pi}\frac{dk}{2\pi}\,e^{-\mathrm ikd}\varphi_g(k),
 \qquad D_n(g)=\det[G_{2(a-b)+1}(g)]_{a,b=0}^{n-1} .
 \label{sn:map-G-bulk}
\end{equation}
We set $D_0=1$; the values assigned to $\varphi_1$ at its two undefined
momenta do not affect the integral. These are the quantities in main-text
Eq.~(\mref{eq:main-GD}). We now establish their connection to long open
chains, including $g=1$.

For each fixed integer separation $d$, the needed statement is
\begin{equation}
 \frac1L\sum_{\substack{1\le i\le L\\1\le i+d\le L}}
       |G^{(L)}_{i+d,i}-G_d|^2\longrightarrow0
       \qquad(L\to\infty).
 \label{sn:map-averaged-limit}
\end{equation}
It says that the squared discrepancy, averaged over all valid origins $i$,
vanishes even though the correlations near an open end can differ from
those of the infinite chain.
To prove it, form the real symmetric matrix
$\mathcal T_L=\left(\begin{smallmatrix}0&T\\T^{\mathsf T}&0\end{smallmatrix}\right)$.
Its eigenvalues are $\pm s_\ell$. Define
$\mathcal S_L=\left(\begin{smallmatrix}0&G^{(L)}\\(G^{(L)})^{\mathsf T}&0\end{smallmatrix}\right)$.
For $g>0$, it is obtained by replacing each eigenvalue of $\mathcal T_L$
by its sign. At $g=0$, the chosen zero-mode occupation also specifies
$\mathcal S_L$ on the two-dimensional zero-energy subspace.
First replace the sign function by the continuous function
$h_\varepsilon(x)=x/\sqrt{x^2+\varepsilon^2}$, with $\varepsilon>0$.
All eigenvalues lie in $[-(1+g),1+g]$. On this interval a polynomial can
approximate $h_\varepsilon$ with arbitrarily small uniform error.
Multiplication by $\mathcal T_L$ moves a physical site index by at most one,
so a polynomial of degree $p$ gives exactly the infinite-chain matrix
entries at origins more than $p$ sites from either end. At fixed $p$ the
fraction of excluded origins vanishes as $L$ grows. This proves
Eq.~\eqref{sn:map-averaged-limit} for $h_\varepsilon$ in place of the sign.

We must also control the error made by this replacement. Let
$\lambda_\ell$, $1\le\ell\le2L$, be the eigenvalues of $\mathcal T_L$,
and let $\|M\|_F^2=\sum_{uv}|M_{uv}|^2$.
For any $\delta>0$, the scalar bound
$|\sgn x-h_\varepsilon(x)|\le\min(1,\varepsilon^2/(2x^2))$
for $x\ne0$ yields
\begin{equation}
 \frac{\|\mathcal S_L-h_\varepsilon(\mathcal T_L)\|_F^2}{2L}
 \le \frac{\#\{\ell:|\lambda_\ell|\le\delta\}}{2L}
       +\frac{\varepsilon^4}{4\delta^4}+O(L^{-1}).
 \label{sn:map-regularization-error}
\end{equation}
Here the last term includes the chosen occupation of the zero-energy
fermion at $g=0$: at most two eigenvectors are affected, independently
of $L$. The first term is the fraction of eigenvalues whose magnitude is
at most $\delta$.
The polynomial argument also gives, for any continuous function $f$,
\begin{equation}
 \lim_{L\to\infty}\frac1{2L}\sum_{\ell=1}^{2L}f(\lambda_\ell)
 =\frac12\int_{-\pi}^{\pi}\frac{dk}{2\pi}
       [f(|t_g(k)|)+f(-|t_g(k)|)] .
 \label{sn:map-spectral-average}
\end{equation}
Approximating the indicator of $|x|\le\delta$ from above by continuous
functions bounds the limiting eigenvalue fraction by the fraction of
momenta for which $|t_g(k)|\le2\delta$.
That fraction tends to zero with $\delta$: for $g<1$ the minimum is
$1-g>0$, and at $g=1$ only $k=\pm\pi/2$ have zero energy.
Taking $L\to\infty$, then $\varepsilon\to0$ at fixed $\delta$, and then
$\delta\downarrow0$ therefore removes the error in
Eq.~\eqref{sn:map-regularization-error}.
The infinite-chain Fourier integral obeys the same estimate, obtained
by splitting the momenta into $|t_g|\le\delta$ and $|t_g|>\delta$.
This proves Eq.~\eqref{sn:map-averaged-limit} for the actual ground-state
contractions.

For fixed $n$, a determinant is a finite sum of products of $n$ entries,
all of magnitude at most one. Replacing its entries by their infinite-chain
values changes it by a bounded finite sum of the entry differences.
Equation~\eqref{sn:map-averaged-limit} consequently gives the correct
spatially averaged limit of both squared products in
Eq.~\eqref{sn:map-finite} at every fixed separation $r=2n+1$.
To take the limit of the full AF sum, we must also bound contributions
from large separations.
Every determinant of a square submatrix of the orthogonal $G^{(L)}$
has magnitude at most one. The same bound applies to $D_n$, since the
infinite-chain Fourier transformation has $|\varphi_g(k)|=1$.
It follows from Eq.~\eqref{sn:map-finite} that the contribution of pairs
with $j-i>R$ to $(L-\AF_L)/L$ is at most
\begin{equation}
 \frac1L\sum_{|u-v|>R}|G^{(L)}_{uv}|^2
 =1-\frac1L\sum_{|u-v|\le R}|G^{(L)}_{uv}|^2 .
\end{equation}
For fixed $R$, Eq.~\eqref{sn:map-averaged-limit} makes the right side tend
to $1-\sum_{|d|\le R}|G_d|^2$. Finally this tends to zero as
$R\to\infty$, because the Fourier identity
$\sum_d|G_d|^2=\int_{-\pi}^{\pi}|\varphi_g(k)|^2dk/(2\pi)=1$ holds.
Thus the summed contribution of large separations can be made arbitrarily
small, uniformly in sufficiently large $L$. Taking the limit in
Eq.~\eqref{sn:map-AF-strings} now gives
\begin{align}
 m(g)&=\lim_{L\to\infty}\frac{\AF_L(g)}L
       =1-\sum_{n=0}^{\infty}a_n(g),\nonumber\\
 a_n(g)&=G_{2n+1}^2D_n^2+G_{-2n-1}^2D_{n+1}^2 .
 \label{sn:map-density}
\end{align}
This establishes main-text Eq.~(\mref{eq:main-mseries}) and proves that
$\mathcal E_L/L\to0$ for the boundary remainder defined in main-text
Eq.~(\mref{eq:main-AF-GD}). The constant correction to $\AF_L$ requires
retaining the finite-chain contractions; it is evaluated below at $g=1$
and perturbatively at small $g$.

\paragraph{Errors from truncating the separation sum or the weak-coupling series.}
If the sum in Eq.~\eqref{sn:map-density} stops at $n=N-1$, the omitted
nonnegative sum is bounded by
$1-\sum_{n=0}^{N-1}(G_{2n+1}^2+G_{-2n-1}^2)$ for $0\le g\le1$.
To derive the coefficients through $g^{12}$ in main-text
Eq.~(\mref{eq:weak}), write $q_j(g)=G_{2j+1}(g)$.
Expanding the two binomial factors in
$\varphi_g(k)=e^{ik}(1+ge^{-2ik})^{1/2}(1+ge^{2ik})^{-1/2}$ gives,
for $|g|<1$,
\begin{equation}
 q_j(g)=\sum_{\substack{a,b\ge0\\b-a=j}}
       \binom{1/2}{a}\binom{-1/2}{b}g^{a+b} .
 \label{sn:map-binomial}
\end{equation}
The series are absolutely convergent. The absolute values of the binomial
coefficients are at most one, so summing a geometric series gives
$|q_n|\le |g|^n/(1-g^2)$ and
$|q_{-n-1}|\le |g|^{n+1}/(1-g^2)$ for $n\ge0$.
Together with $|D_n|\le1$, these inequalities imply
\begin{equation}
 \sum_{n\ge7}a_n(g)\le
 \frac{g^{14}(1+g^2)}{(1-g^2)^3} .
\end{equation}
It is therefore sufficient to expand the first seven terms of
Eq.~\eqref{sn:map-density}, evaluating their finite determinants from
Eq.~\eqref{sn:map-binomial} and retaining powers below $g^{14}$.
Since $q_j(-g)=(-1)^j q_j(g)$, the row and column sign changes cancel
in $D_n$, so each $D_n$ and $a_n$ is even in $g$.
This proves an $O(g^{14})$ remainder near $g=0$ for the expansion displayed
in main-text Eq.~(\mref{eq:weak}). The critical value is evaluated from the
convergent separation sum in Sec.~\ref{sn:crit}.

\section{AF at the transition and its approach from below}
\label{sn:crit}

\textit{Convergence and accuracy of the critical slope.}
We first bound the error made by truncating the exact critical AF
series, and then justify taking its near-critical limit term by term.
Use the definitions of $G_d(g)$ and $D_n(g)$ in main-text
Eq.~(\mref{eq:main-GD}), and write
\[
 r_n=2n+1,\qquad d_n=D_n(1),\qquad
 h_n=G_{r_n}(1)=G_{-r_n}(1)=\frac{2(-1)^n}{\pi r_n}.
\]
The critical determinant product, main-text
Eq.~(\mref{eq:main-critical-product}), gives
\begin{equation}
 \frac{d_{n+1}}{d_n}
 =\frac{\Gamma(n+1)^2}
 {\Gamma(n+\tfrac12)\Gamma(n+\tfrac32)}<1.
 \label{sn:critical-ratio}
\end{equation}
Here $\Gamma(x)=\int_0^\infty u^{x-1}e^{-u}\,du$. The inequality
follows directly by applying Cauchy--Schwarz to the integral for
$\Gamma(n+1)$, with factors
$u^{(n-1/2)/2}e^{-u/2}$ and $u^{(n+1/2)/2}e^{-u/2}$.
Stirling's expansion
$\ln\Gamma(x)=(x-\tfrac12)\ln x-x+\tfrac12\ln(2\pi)
+1/(12x)+O(x^{-3})$
gives $\ln(d_{n+1}/d_n)=-1/(4n)+O(n^{-2})$.
Summing this relation shows that $0<d_n\le C(n+1)^{-1/4}$.
Throughout this section, $C$ denotes a positive bound independent of
$n$ and of sufficiently small $\epsilon$; its value may change between
inequalities.

Explicitly, define the truncated critical slope by
\begin{equation}
 m_{c,N}=1-\frac4{\pi^2}\sum_{n=0}^{N-1}
 \frac{d_n^2+d_{n+1}^2}{r_n^2},\qquad m_c=\lim_{N\to\infty}m_{c,N}.
 \label{sn:critical-truncated}
\end{equation}
Positivity and monotonicity of $d_n$ imply, for $N\ge1$,
\begin{equation}
 0\le m_{c,N}-m_c
 \le\frac{8d_N^2}{\pi^2}\sum_{n=N}^\infty r_n^{-2}
 \le\frac{4d_N^2}{\pi^2(2N-1)}.
 \label{sn:critical-numerical-error}
\end{equation}
Thus the truncation error is $O(N^{-3/2})$. Summing the recurrence
with $N=4\,000\,000$ gives $m_c\simeq0.3797775164$; the bound
in Eq.~\eqref{sn:critical-numerical-error} is less than
$1.1\times10^{-11}$. Extra arithmetic precision is used so that
round-off does not limit these displayed digits.

\textit{Bounds valid up to the critical point.}
For $0\le g<1$, define
\[
 \varphi_g(k)=\frac{e^{ik}+ge^{-ik}}{|e^{ik}+ge^{-ik}|},\qquad
 \sigma_g(\theta)=\frac{1+ge^{-i\theta}}{|1+ge^{-i\theta}|}.
\]
These satisfy $\varphi_g(k)=e^{ik}\sigma_g(2k)$. The continuous
phase of $\varphi_g$ increases by $2\pi$ over $[-\pi,\pi]$, with
derivative $(1-g^2)/(1+g^2+2g\cos2k)>0$.
Integration by parts in the Fourier definition of $G_d$ therefore
gives
\begin{equation}
 |G_d(g)|\le\frac1{2\pi|d|}\int_{-\pi}^{\pi}|\varphi'_g(k)|\,dk
 =\frac1{|d|},\qquad d\ne0.
 \label{sn:fourier-uniform}
\end{equation}
The explicit coefficients at $g=1$ satisfy the same bound.

The determinant matrix can equivalently be written
\begin{equation}
 [Q_n(g)]_{ab}
 =\int_{-\pi}^{\pi}\frac{d\theta}{2\pi}
       e^{-i(a-b)\theta}\sigma_g(\theta),\quad
 0\le a,b<n,\qquad D_n(g)=\det Q_n(g).
 \label{sn:Q-angular}
\end{equation}
For a vector $z$, form the polynomial
$f_z(\theta)=\sum_{b=0}^{n-1}z_b e^{ib\theta}$.
The components of $Q_nz$ are $n$ of the Fourier coefficients of
$\sigma_g f_z$. Since $|\sigma_g|=1$, Parseval's identity gives
$\|Q_nz\|^2\le\int|\sigma_g f_z|^2d\theta/(2\pi)=\|z\|^2$.
Every singular value of $Q_n$ is consequently at most one, and
$|D_n(g)|\le1$. Isolated undefined values of $\sigma_1$ have no
effect on these integrals. Together with
Eq.~\eqref{sn:fourier-uniform}, this bounds the omitted terms in
the AF series by $2\sum_{n\ge N}r_n^{-2}$, uniformly in
$0\le g\le1$. This proves the continuity argument of main-text
Eq.~(\mref{eq:main-continuity-tail}). A stronger estimate is needed
to determine how the endpoint difference quotient diverges.

\textit{Change of each AF term near criticality.}
Set $g=1-\epsilon$, with $0<\epsilon<1$, and
$\Lambda=\epsilon\ln(1/\epsilon)$.
The summand in the bulk AF formula is
\begin{equation}
 a_n(g)=G_{r_n}(g)^2D_n(g)^2+G_{-r_n}(g)^2D_{n+1}(g)^2,
 \qquad m(g)=1-\sum_{n\ge0}a_n(g).
 \label{sn:AF-summand}
\end{equation}
This is main-text Eqs.~(\mref{eq:main-physical-strings}) and
(\mref{eq:main-mseries}). Write $p_n=G_{r_n}(g)$,
$q_n=G_{-r_n}(g)$, and split the change exactly as
$a_n(g)-a_n(1)=W_n+P_n$, where
\begin{align}
 W_n&=(p_n^2-h_n^2)d_n^2+(q_n^2-h_n^2)d_{n+1}^2,\nonumber\\
 P_n&=p_n^2[D_n(g)^2-d_n^2]
       +q_n^2[D_{n+1}(g)^2-d_{n+1}^2].
 \label{sn:WP-split}
\end{align}
The purpose of the following bounds is to control the sum of these
changes after division by $\Lambda$, including distances $n$ that
grow as $\epsilon\to0$.

The elementary inequality
$|u/|u|-v/|v||\le2|u-v|/|v|$ gives
\begin{equation}
 |\sigma_{1-\epsilon}(\theta)-\sigma_1(\theta)|
 \le\min\left(2,\frac{\epsilon}{|\cos(\theta/2)|}\right).
 \label{sn:angular-difference}
\end{equation}
The angular integral is $O(\Lambda)$: the region within distance
$\epsilon$ of $\theta=\pm\pi$ contributes $O(\epsilon)$, and its
complement contributes at most
$C\epsilon\int_\epsilon^1dq/q$.
Consequently $|G_d(g)-G_d(1)|\le C\Lambda$ uniformly in $d$.
Using Eq.~\eqref{sn:fourier-uniform} and
$d_n\le C(n+1)^{-1/4}$ in Eq.~\eqref{sn:WP-split} yields
\begin{equation}
 |W_n|/\Lambda\le C(n+1)^{-3/2}.
 \label{sn:W-bound}
\end{equation}

We next need two bounds on the determinants. The first is
\begin{equation}
 |D_n(g)-d_n|\le\|Q_n(g)-Q_n(1)\|_{\rm tr}\le Cn\Lambda,
 \label{sn:crit-det}
\end{equation}
where the trace norm $\|X\|_{\rm tr}$ is the sum of the singular
values of $X$. For the first inequality, interpolate linearly between
the two matrices. Each intermediate matrix has singular values at
most one. The derivative of its determinant with respect to an
entry is the corresponding cofactor, namely the determinant after
deleting that entry's row and column, multiplied by its alternating
sign. The matrix of these derivatives has largest singular value
at most one: its singular values are products of $n-1$ singular
values of the original matrix. The absolute determinant derivative
along the interpolation is therefore bounded by the trace norm
of $Q_n(g)-Q_n(1)$; integration proves the first inequality.
This argument extends to singular matrices by continuity.
For the second, Eq.~\eqref{sn:Q-angular} writes the difference as
\[
 Q_n(g)-Q_n(1)=\int_{-\pi}^{\pi}\frac{d\theta}{2\pi}
 [\sigma_g(\theta)-\sigma_1(\theta)]v(\theta)v(\theta)^\dagger,
 \qquad v_a=e^{-ia\theta}.
\]
The rank-one matrix $vv^\dagger$ has trace norm $n$, so
Eq.~\eqref{sn:angular-difference} proves the stated bound.

\textit{Positivity and monotonicity of the determinants.}
The second set of bounds is
\begin{equation}
 0\le D_{n+1}(g)\le D_n(g),\qquad D_n(g)\ge D_n(1)=d_n,
 \quad 0\le g\le1.
 \label{sn:D-monotone}
\end{equation}
To prove them, we identify the same determinant with a spin
correlation in an auxiliary ferromagnetic Ising chain,
\begin{equation}
 H_I=-\sum_j(s_j^xs_{j+1}^x+g s_j^z),
 \label{sn:aux-Ising}
\end{equation}
where $s_j^\alpha$ are Pauli matrices. This auxiliary model is
introduced only to establish inequalities for $D_n$.
Define Majoranas
$\alpha_j=(\prod_{l<j}s_l^z)s_j^x$ and
$\beta_j=(\prod_{l<j}s_l^z)s_j^y$. Then
\[
 H_I=-i\sum_j\alpha_{j+1}\beta_j+ig\sum_j\alpha_j\beta_j,
 \qquad
 s_0^xs_n^x=\prod_{j=0}^{n-1}(-i\beta_j\alpha_{j+1}).
\]
The ground state of this quadratic Hamiltonian has mixed
contraction
\[
 \langle i\alpha_{j+d}\beta_j\rangle_I
 =\int_{-\pi}^{\pi}\frac{d\theta}{2\pi}
 e^{-id\theta}\frac{e^{i\theta}-g}{|e^{i\theta}-g|}.
\]
Wick's theorem applied to the displayed spin product therefore
gives the determinant with entries
\[
 \int_{-\pi}^{\pi}\frac{d\theta}{2\pi}
 e^{-i(a-b)\theta}\frac{1-ge^{-i\theta}}{|1-ge^{-i\theta}|}.
\]
Changing $\theta$ to $\theta+\pi$ multiplies entry $(a,b)$ by
$(-1)^{a-b}$ and changes its remaining factor to $\sigma_g$.
The row and column signs cancel in the determinant. Thus
\begin{equation}
 D_n(g)=\langle s_0^xs_n^x\rangle_I
 \label{sn:Ising-correlation}
\end{equation}
in the infinite-chain zero-temperature limit of the thermal state.
Only the even two-spin correlation is needed here.

For completeness, the correlation inequalities needed here can
be obtained from a classical spin representation. At inverse
temperature $\beta$, divide $e^{-\beta H_I}$ into $M$ factors
with $h=\beta/M$ and insert $s^x$ eigenstates between them.
The product formula
\[
 e^{-\beta H_I}=\lim_{M\to\infty}
 [e^{h\sum_j s_j^xs_{j+1}^x}e^{hg\sum_j s_j^z}]^M
\]
yields Ising variables $\sigma_{j,\tau}=\pm1$ on a spatial lattice
and $M$ imaginary-time slices. Their probability weight is
proportional to
\begin{equation}
 \exp\!\left[\sum_{j,\tau}
 \bigl(h\sigma_{j,\tau}\sigma_{j+1,\tau}
 +K_\tau\sigma_{j,\tau}\sigma_{j,\tau+1}\bigr)\right],
 \quad K_\tau=\tfrac12\ln\coth(hg)>0.
 \label{sn:classical-weight}
\end{equation}
Indeed, $\langle\sigma|e^{hg s^z}|\sigma'\rangle$ equals
$\cosh(hg)$ for equal spins and $\sinh(hg)$ for unequal spins,
which gives this $K_\tau$ up to a common factor.
The index $\tau$ is periodic under the thermal trace. Both
couplings are ferromagnetic (positive), and $K_\tau$ decreases
with $g$. The ferromagnetic correlation inequality states that a
two-spin expectation cannot decrease when any positive pair
coupling is increased~\cite{KellySherman1968}. Applying it to
the same-time correlation corresponding to
Eq.~\eqref{sn:Ising-correlation}, and taking infinite spatial
volume followed by $M\to\infty$ and $\beta\to\infty$,
proves $D_n(g)\ge D_n(1)$. The case $g=0$ follows by a limit.

Monotonicity in separation follows from a transfer matrix along
the spatial direction of Eq.~\eqref{sn:classical-weight}.
A column is a configuration $s=(\sigma_1,\ldots,\sigma_M)$.
The matrix between adjacent columns is
\[
 T_{s,s'}=\exp\!\left[h\sum_\tau\sigma_\tau\sigma'_\tau
 +\frac{K_\tau}{2}\sum_\tau
 (\sigma_\tau\sigma_{\tau+1}+\sigma'_\tau\sigma'_{\tau+1})\right].
\]
It equals $B A^{\otimes M}B$, with
$B_{s,s}=\exp[(K_\tau/2)\sum_\tau\sigma_\tau\sigma_{\tau+1}]$
and
\[
 A=\begin{pmatrix}e^h&e^{-h}\\e^{-h}&e^h\end{pmatrix}.
\]
Both eigenvalues of $A$ are positive for $h>0$, so $T$ is
positive definite. All its entries are positive, and its largest
eigenvalue $\lambda_0$ is nondegenerate. Write its orthonormal
eigenvectors as $|j\rangle$, with $0<\lambda_j\le\lambda_0$,
and define $S_{s,s}=\sigma_1$ to measure one spin in a column.
The infinite-spatial-chain correlation at separation $n$ is
\begin{equation}
 \sum_j|\langle j|S|0\rangle|^2
       (\lambda_j/\lambda_0)^n.
 \label{sn:transfer-correlation}
\end{equation}
Every coefficient is nonnegative and every eigenvalue ratio lies
in $(0,1]$. The correlation is therefore nonnegative and decreases
with $n$. These inequalities persist in the limits defining
Eq.~\eqref{sn:Ising-correlation}, proving the other part of
Eq.~\eqref{sn:D-monotone}.

\textit{Interchanging the sum and the endpoint limit.}
Choose a fixed $2/3<\alpha<1$ and
$N=\lfloor\Lambda^{-\alpha}\rfloor$. From
Eqs.~\eqref{sn:crit-det} and \eqref{sn:D-monotone},
\[
 0\le D_n(g)^2-d_n^2
 \le C[(n+1)^{3/4}\Lambda+n^2\Lambda^2].
\]
Using this in $P_n$ and the Fourier bound gives
\begin{equation}
 \frac1\Lambda\sum_{R<n\le N}P_n
 \le C[(R+1)^{-1/4}+N\Lambda].
 \label{sn:near-tail}
\end{equation}
For the remaining terms, $D_n(g)\le D_N(g)
\le C[N^{-1/4}+N\Lambda]$ whenever $n>N$. Hence
\begin{align}
 \sum_{n>N}P_n&\le C D_N(g)^2/N\nonumber\\
 &\le C[N^{-3/2}+\Lambda N^{-1/4}+\Lambda^2N]
 =o(\Lambda).
 \label{sn:far-tail}
\end{align}
The last step uses $\alpha>2/3$ for the first term and
$\alpha<1$ for the last. Combining these bounds with
Eq.~\eqref{sn:W-bound} proves
\begin{equation}
 \limsup_{\epsilon\downarrow0}
 \left|\sum_{n>R}\frac{a_n(1-\epsilon)-a_n(1)}{\Lambda}\right|
 \le C(R+1)^{-1/4}.
 \label{sn:endpoint-tail}
\end{equation}
For every fixed $n$, main-text
Eq.~(\mref{eq:main-response-term}) gives
\[
 \lim_{\epsilon\downarrow0}
 \frac{a_n(1-\epsilon)-a_n(1)}{\Lambda}
 =\ell_n=\frac4{\pi^2}
 \frac{(3n+1)d_n^2-nd_{n+1}^2}{(2n+1)^2}.
\]
Equation~\eqref{sn:endpoint-tail} justifies taking
$\epsilon\downarrow0$ in a finite sum and subsequently
$R\to\infty$. Since $\ell_n>0$ and
$\ell_n=O((n+1)^{-3/2})$, the resulting coefficient is finite
and positive:
\begin{equation}
 m_c-m(1-\epsilon)
 =C_{\log}\epsilon\ln(1/\epsilon)
   +o(\epsilon\ln(1/\epsilon)),\qquad
 C_{\log}=\sum_{n\ge0}\ell_n\simeq0.59272.
 \label{sn:endpoint-conclusion}
\end{equation}
Thus the left endpoint difference quotient
$[m_c-m(1-\epsilon)]/\epsilon$ diverges logarithmically, although
$m(g)$ is continuous at $g=1$. This is the assertion in main-text
Eq.~(\mref{eq:critical-log}). It does not establish a pointwise
asymptotic formula for $m'(g)$, which would additionally require
control of the derivative of the remainder.

\paragraph{Exact finite-chain AF and extrapolated intercept.}
We now evaluate the AF of a finite open chain at $g=1$, including
the end effects, to estimate the constant term left after subtracting
$m_{\rm c}L$. The starting point is the physical-correlation formula,
main-text Eq.~(\mref{eq:main-AF-pairs}), or equivalently
\begin{equation}
 \mathcal A_L=L-\sum_{\substack{i<j\\j-i\ {\rm odd}}}
       \bigl[S_x(i,j)^2+S_z(i,j)^2\bigr].
 \label{sn:finite-AF-start}
\end{equation}
The strings $S_x,S_z$ and their finite-chain determinants were
defined in Sec.~\ref{sn:map}. Unlike the bulk expression in
main-text Eq.~(\mref{eq:main-AF-GD}), this calculation retains their
dependence on both endpoints $i,j$.

At $g=1$, the auxiliary fermions $f_j=(a_j+i b_j)/2$ have
Hamiltonian $-2t\sum_{j=1}^{L-1}(f_j^\dagger f_{j+1}+\mathrm{h.c.})$.
For even $L$, its absolute ground state occupies the $L/2$
negative-energy one-particle eigenfunctions
$\varphi_q(j)=\sqrt{2/(L+1)}\sin[\pi qj/(L+1)]$,
$q=1,\ldots,L/2$. Thus, with $N=L+1$,
\begin{equation}
 K_{ij}:=G^{(L)}_{ij}(1)=\langle i a_i b_j\rangle
 =\frac4N\sum_{q=1}^{L/2}\sin\frac{\pi qi}{N}
       \sin\frac{\pi qj}{N}-\delta_{ij}.
 \label{sn:critical-open-kernel}
\end{equation}
Here $K$ is symmetric and vanishes when $i,j$ have the same parity.
For an interval $[i,j]$ containing an even number of sites, let
$D[i,j]$ be the absolute determinant of the submatrix of $K$
with even site indices as rows and odd site indices as columns,
both restricted to this interval; set $D[\varnothing]=1$.
Depending on the parity of $i$, this submatrix is either the block
in Eq.~\eqref{sn:map-finite} or its transpose, which has the same
determinant. That equation consequently gives
$S_x(i,j)^2=K_{ij}^2D[i+1,j-1]^2$ and
$S_z(i,j)^2=K_{ij}^2D[i,j]^2$. Substitution in
Eq.~\eqref{sn:finite-AF-start} proves
\begin{equation}
 \mathcal A_L=L-\sum_{\substack{i<j\\j-i\ {\rm odd}}}
 K_{ij}^2\bigl(D[i+1,j-1]^2+D[i,j]^2\bigr).
 \label{sn:crit-finite}
\end{equation}
This formula uses the absolute ground state just specified. Its
comparison with the even-physical-parity ground states in the main
text uses $L=0\pmod4$, for which the sectors coincide.

To evaluate all these determinants without separately factorizing
each matrix, put $h=\pi/(2N)$ and $x_k=\sin^2(hk)$.
Summing Eq.~\eqref{sn:critical-open-kernel} gives, for even $e$ and
odd $o$,
\begin{equation}
 K_{eo}=(-1)^{(e+o+1)/2}
       \frac{2\sin(he)\cos(ho)}{N(x_e-x_o)}.
 \label{sn:critical-cauchy-entry}
\end{equation}
The sign factors separately into a row sign and a column sign.
For the sets $E,O$ of even and odd sites in $[i,j]$, with
$|E|=|O|=n$, the Cauchy determinant identity therefore yields
\begin{equation}
 D[i,j]=\left(\frac2N\right)^n
  \prod_{e\in E}\sin(he)\prod_{o\in O}\cos(ho)
  \frac{\displaystyle\prod_{\substack{e<e'\\e,e'\in E}}(x_{e'}-x_e)
                  \prod_{\substack{o<o'\\o,o'\in O}}(x_{o'}-x_o)}
       {\displaystyle\prod_{e\in E,\,o\in O}|x_e-x_o|}.
 \label{sn:critical-cauchy-product}
\end{equation}
All differences in the numerator are positive. Taking logarithms
avoids products of many small numbers. Define
\begin{align}
 w_k&=\tfrac12\ln(2/N)+
 \begin{cases}\ln\sin(hk),&k\text{ even},\\
               \ln\cos(hk),&k\text{ odd},\end{cases}\nonumber\\
 Q(i,j)&=\sum_{k=i}^j w_k+
       \sum_{i\leq k<l\leq j}(-1)^{k-l}\ln(x_l-x_k).
 \label{sn:critical-logdet}
\end{align}
For even-length intervals $Q(i,j)=\ln D[i,j]$.
For odd-length intervals the same sum merely defines an auxiliary
quantity; no determinant of a rectangular matrix is intended.
Set $Q(i,i-1)=0$.

The identity $x_j-x_k=\sin[h(j+k)]\sin[h(j-k)]$ reduces the
increment of this double sum to a precomputed one-dimensional sum:
\begin{align}
 A_s&=\sum_{q=1}^s(-1)^q\ln\sin(hq),\qquad A_0=0,\nonumber\\
 Q(i,j)&=Q(i,j-1)+w_j+A_{2j-1}-A_{i+j-1}+A_{j-i}.
 \label{sn:critical-logdet-recurrence}
\end{align}
This gives a direct evaluation of Eq.~\eqref{sn:crit-finite}.
Precompute $A_0,\ldots,A_{2L-1}$ and advance the right endpoint
$j=1,\ldots,L$. For each $j$, form $Q(i,j)$ for $1\leq i\leq j$
from the preceding array $Q(i,j-1)$. Whenever $j-i$ is odd,
subtract
$K_{ij}^2\{\exp[2Q(i+1,j-1)]+\exp[2Q(i,j)]\}$ from an
accumulator initialized to $L$. The first exponential is obtained
from the preceding array, including $Q(j,j-1)=0$ for nearest
neighbors. Keeping those two arrays until the step is complete
requires $O(L)$ memory, and the total number of operations is
$O(L^2)$.

Using the independently evaluated $m_{\rm c}$ of main-text
Eq.~(\mref{eq:mc-main}), the residual
$B_L=\mathcal A_L-m_{\rm c}L$ [main-text
Eq.~(\mref{eq:main-critical-residual})] is
$B_{1000}=-1.01038712$ and $B_{128000}=-1.01313832$.
Fitting $B_L=b+c/\sqrt L+d/L$ over $4000\leq L\leq128000$
gives $b=-1.01339993$; moving the lower limit to $8000$ gives
$-1.01339995$. Thus $b(1)\simeq-1.01340$ is an extrapolation
of exact finite-chain values. The fit supplies neither a closed
expression for $b(1)$ nor an analytic proof of the assumed
$L^{-1/2}$ correction.

\section{Weak-interaction coefficients for the two models}
\label{sn:pert}
We derive the leading AF of the open Kitaev chain, including its
constant term at order $g^4$, and evaluate the order-$g^2$ bulk
coefficient of the $t$--$V$ chain. The latter calculation does not
determine a subleading constant for the $t$--$V$ model.

\subsection{Interacting Kitaev chain}
Our target is the finite-chain AF
$\mathcal A_L=4[\operatorname{Tr}C-\sum_{ij}|C_{ij}|^2-
\sum_{ij}|F_{ij}|^2]$, with $C_{ij}=\langle c_i^\dagger c_j\rangle$
and $F_{ij}=\langle c_i c_j\rangle$ [main-text
Eq.~(\mref{eq:AFphysicalCF})]. AF is invariant under a Gaussian
unitary transformation, so it can instead be evaluated after the
quadratic corrections to the ground state have been removed.
We calculate the first remaining four-quasiparticle component and
then insert its weight into this AF formula.

Use the physical Majoranas $A_j=c_j+c_j^\dagger$ and
$B_j=i(c_j^\dagger-c_j)$, and the modes
$q_j=(B_j+iA_{j+1})/2$, $1\leq j\leq L-1$, of main-text
Eq.~(\mref{eq:mre-dimers}). The edge mode is
$q_0=(A_1+i s B_L)/2$, where $s=\pm1$ is chosen for the prescribed
physical parity. The state $|\Omega\rangle$ is annihilated by all
the $q_j$, including $q_0$. At $g=0$,
$H_0=t\sum_{j=1}^{L-1}(2q_j^\dagger q_j-1)$: a bulk-mode
occupation costs $2t$, and the edge mode costs zero energy.
Writing $H=H_0+g\sum_{j=1}^{L-1}W_j$, factor the perturbation as
\begin{equation}
 W_j=tT_j z_j,\qquad T_j=-iA_jB_{j+1},\qquad
 z_j=1-2q_j^\dagger q_j=-iB_jA_{j+1}.
 \label{sn:pert-bond}
\end{equation}
Here $z_j$ refers to the occupation of mode $q_j$, not to the
physical-site occupation $n_j$.

Because $z_j|\Omega\rangle=|\Omega\rangle$, the state
$T_j|\Omega\rangle$ contains the pair of occupied mode labels
\begin{equation}
 J_j=\begin{cases}
 \{0,2\},&j=1,\\
 \{j-1,j+1\},&2\leq j\leq L-2,\\
 \{0,L-2\},&j=L-1.
 \end{cases}
 \label{sn:pert-pair-labels}
\end{equation}
Its excitation energy is $\Delta_j=4t$ in the interior and $2t$
at either end. First-order perturbation theory therefore gives
$|u_1\rangle=-\sum_j(t/\Delta_j)T_j|\Omega\rangle$ in
$|\psi_g\rangle=|\Omega\rangle+g|u_1\rangle+g^2|u_2\rangle+
O_L(g^3)$, as in main-text Eqs.~(\mref{eq:af-RS-state}) and
(\mref{eq:af-first-order-pairs}).

Only two disjoint pairs $J_j,J_k$ can produce four occupied modes
at second order. The two possible orders of applying the
perturbations contribute to $T_jT_k|\Omega\rangle$ the coefficient
\begin{equation}
 \frac{\sigma_{jk}t^2}{\Delta_j+\Delta_k}
 \left(\frac1{\Delta_j}+\frac1{\Delta_k}\right)
 =\frac{\sigma_{jk}t^2}{\Delta_j\Delta_k},\qquad
 \sigma_{jk}=\begin{cases}-1,&|j-k|=1,\\+1,&|j-k|\ne1.
 \end{cases}
 \label{sn:pert-two-bonds}
\end{equation}
Indeed, the $T$ operators commute, whereas $z_j$ changes sign
on $T_k|\Omega\rangle$ precisely when $k=j\pm1$.
The intermediate and final excitation energies give the
denominators displayed in Eq.~\eqref{sn:pert-two-bonds}.

Let $K_1$ be the anti-Hermitian quadratic operator with
$K_1|\Omega\rangle=|u_1\rangle$, defined in main-text
Eq.~(\mref{eq:af-K1}). In the Gaussian state
$e^{gK_1}|\Omega\rangle$, the four-particle component is
$g^2\Pi_4K_1^2|\Omega\rangle/2$, where $\Pi_4$ projects onto
four occupied $q$ modes. Its coefficient for the same disjoint
pair is $+g^2t^2/(\Delta_j\Delta_k)$, the product of the two
first-order pair amplitudes. The transformation
$|\bar\psi_g\rangle=S_g^\dagger|\psi_g\rangle$, with
$S_g=e^{gK_1+g^2K_2}$ of main-text Eq.~(\mref{eq:af-Gaussian-S}),
subtracts this contribution. The additional quadratic operator
$K_2$ removes the second-order two-particle component and does
not affect the four-particle component at this order. Therefore
only adjacent bonds survive:
\begin{equation}
 \Pi_4|\bar\psi_g\rangle
 =-2g^2\sum_{j=1}^{L-2}
 \frac{t^2T_jT_{j+1}|\Omega\rangle}{\Delta_j\Delta_{j+1}}
 +O_L(g^3).
 \label{sn:pert-four}
\end{equation}

For even $L\geq6$, these $L-2$ normalized four-mode occupation
states are distinct and hence orthogonal. The $L-4$ terms
$j=2,\ldots,L-3$ have amplitude of magnitude
$2g^2t^2/(4t)^2=g^2/8$; the two terms $j=1,L-2$ have
magnitude $2g^2t^2/(2t\,4t)=g^2/4$. Their squared weights add:
\begin{equation}
 w=\|\Pi_4\bar\psi_g\|^2
   =(L-4)\frac{g^4}{64}+2\frac{g^4}{16}+O_L(g^5)
   =\frac{L+4}{64}g^4+O_L(g^5).
 \label{sn:pert-four-weight}
\end{equation}
In the $q$ basis, the trace of the one-particle density matrix is
$4w+O_L(g^5)$, because each of these configurations contains
four quasiparticles. Its squared entries and those of the anomalous
matrix do not contribute at order $g^4$. Applying the AF formula
at the start of this subsection gives
\begin{equation}
 \mathcal A_L(g)=16w+O_L(g^5)
     =\left(\frac L4+1\right)g^4+O_L(g^5).
 \label{sn:pert-open-AF}
\end{equation}
This proves main-text Eqs.~(\mref{eq:af-fourqp-weight}) and
(\mref{eq:af-finite-weak}), including the constant $+g^4$ from
the ends. The expansion takes $g\to0$ at fixed even $L\geq6$;
the subscript $L$ allows the remainder bound to depend on size.
It does not prove a uniform error bound as $L\to\infty$.

\subsection{\texorpdfstring{$t$--$V$}{t--V} model}
For this model the quantity to evaluate is the leading quadratic
response of the AF per site,
\begin{align}
 \beta&:=\lim_{L\to\infty}\frac1L\lim_{g\to0}
                   \frac{\mathcal A_L(g)}{g^2}\nonumber\\
 &=\frac{128}{\pi^3}\int_0^{\pi/2}\frac{da}{\sin^2a}
   \int_0^a dx\int_0^a dy\,
       \frac{\sin^2x\sin^2y}{(\cos x+\cos y)^2}.
 \label{sn:pert-beta-start}
\end{align}
This is main-text Eq.~(\mref{eq:tv-threefold-response}), with
$g=V/(4t)$. For clarity, we first specify its momentum variables,
then evaluate the integral.

The finite-size perturbation calculation uses a half-filled ring
with periodic or antiperiodic fermion boundary conditions chosen
so that no allowed momentum lies at either Fermi point. Its
one-particle energies are $\epsilon_k=-2t\cos k$.
The first-order excited determinants have two holes $h_1,h_2$
inside the Fermi sea and two particles $p_1,p_2$ outside it.
For $H=H_0+gW$, the matrix element is
\begin{equation}
 \langle p_1p_2;h_1h_2|W|F\rangle
 =\frac{8t}{L}\bigl[\cos(p_1-h_1)-\cos(p_1-h_2)\bigr],
 \label{sn:pert-tv-element}
\end{equation}
when total momentum is conserved, and zero otherwise
[main-text Eq.~(\mref{eq:tv-matrix-element})]. Set
$h_{1,2}=S/2\pm x$ and $p_{1,2}=\pi+S/2\pm y$ modulo $2\pi$.
Their allowed ranges are $|S|<\pi$ and
$|x|,|y|<a=(\pi-|S|)/2$. The cosine difference is
$-2\sin x\sin y$, and the excitation energy is
$4t\cos(S/2)(\cos x+\cos y)$. Thus the squared coefficient
of each determinant in the first-order state is
\begin{equation}
 |b_e|^2=\frac{16}{L^2}
   \frac{\sin^2x\sin^2y}
        {\cos^2(S/2)(\cos x+\cos y)^2}.
 \label{sn:pert-tv-weight}
\end{equation}
Each such determinant has four particle or hole quasiparticles,
so $\lim_{g\to0}\mathcal A_L/g^2=16\sum_e|b_e|^2$.
The change from $(h_1,h_2,p_1)$ to $(S,x,y)$ has Jacobian of
absolute value one. Replacing these three independent momentum
sums by integrals gives $(L/2\pi)^3$, with an additional factor
$1/(2!2!)$ because permutations within the particle pair and the
hole pair describe the same determinant. Restricting to positive
$x,y,S$ multiplies by eight, and $S=\pi-2a$ supplies a further
factor two. Together these factors give exactly
Eq.~\eqref{sn:pert-beta-start}.

The denominator can vanish only as $S\to0$ and
$|x|,|y|\to\pi/2$. To check that this does not obstruct the
momentum-integral limit, write $u=\pi/2-|x|$ and
$v=\pi/2-|y|$. The squared energy denominator is of order
$(u+v)^{-2}$, but the allowed $S$ interval has length at most
$4\min(u,v)$. The contribution with $u+v<\varepsilon$ is
therefore $O(\varepsilon)$. The same bound holds for the
discrete momenta: the region $u+v$ of order $j/L$, in an
interval of width $O(1/L)$, contains $O(j^2)$ choices of the
three independent momentum labels $(S,x,y)$. Each has weight
$O(L^{-3})$ and squared denominator $O(L^2/j^2)$, giving
$O(1/L)$ per such interval and $O(\varepsilon)$ in total.
Away from this region the integrand is bounded and continuous.

Since the integrand in Eq.~\eqref{sn:pert-beta-start} is
nonnegative, we can interchange its integrations. At fixed
$x,y\in[0,\pi/2]$, the range of $a$ is
$\max(x,y)\leq a\leq\pi/2$, and
$\int_{\max(x,y)}^{\pi/2}da/\sin^2a=\cot[\max(x,y)]$.
The symmetry under $x\leftrightarrow y$ then reduces the
square to the triangle $x\geq y$:
\begin{equation}
 \beta=\frac{256}{\pi^3}\int_0^{\pi/2}\sin^2y\,dy
       \int_y^{\pi/2}\frac{\sin x\cos x}{(\cos x+\cos y)^2}\,dx.
 \label{sn:pert-beta-triangle}
\end{equation}
For $c=\cos y>0$, substitute $z=\cos x$ and then $u=z/c$:
\begin{equation}
 \int_y^{\pi/2}\frac{\sin x\cos x}{(\cos x+c)^2}\,dx
 =\int_0^c\frac{z\,dz}{(z+c)^2}
 =\int_0^1\frac{u\,du}{(1+u)^2}=\ln2-\frac12.
 \label{sn:pert-beta-inner}
\end{equation}
Finally, $\int_0^{\pi/2}\sin^2y\,dy=\pi/4$, so
\begin{equation}
 \boxed{\displaystyle\beta=\frac{16(4\ln2-2)}{\pi^2}.}
 \label{sn:pert-beta}
\end{equation}

The order of limits in Eq.~\eqref{sn:pert-beta-start} matters:
we first extract the $g^2$ coefficient at each finite size, then
take its thermodynamic limit. Calling $\beta$ the quadratic
coefficient of the open-chain bulk density $m(g)$ additionally
requires that these limits can be interchanged and that the
bulk coefficient is independent of boundary conditions. The
ring calculation alone does not establish either statement.
In an open chain, first-order single particle--hole terms may
also occur; a number-conserving quadratic unitary removes
them without changing AF. This explains why such terms are
not an extra source of the leading AF, but it does not by
itself prove boundary independence.

The same four-quasiparticle states also give the leading MRE.
Using $M_2=16w f(\zeta)$ at leading order in their total
weight $w$ [main-text Eq.~(\mref{eq:mre-fourqp-factor})] gives,
for the ring and the same order of limits,
\begin{equation}
 \lim_{L\to\infty}\lim_{g\to0}\frac{M_2(L,g;\zeta)}{Lg^2}
 =\beta\left[\frac{\sin^2(2\zeta)}4-
                 \frac{\sin^4(2\zeta)}{16}\right].
 \label{sn:pert-tv-mre}
\end{equation}
This is a weak-interaction result at fixed angle. It is distinct
from $M_2=\mathcal A_L\zeta^2+O_L(\zeta^4)$, the expansion
at small angle which requires no weak interaction [main-text
Eq.~(\mref{eq:mre-af-curvature})]. The boundary and limit-order
qualifications stated above also apply to
Eq.~\eqref{sn:pert-tv-mre}.

\section{Numerical settings for the AF and the angular MRE}
\label{sn:num}

\paragraph{Antiflatness.}
We obtained the even-parity ground state of the open Kitaev chain,
without a boundary pinning field, by two-site DMRG using ITensors
and ITensorMPS~\cite{White1992,Schollwoeck2011,Fishman2022}.
The normal and anomalous correlators in the physical occupation basis are
$C_{ij}=\langle c_i^\dagger c_j\rangle$ and
$F_{ij}=\langle c_i c_j\rangle$. We contracted these correlators,
including the fermionic strings, and evaluated main-text
Eq.~(\mref{eq:AFphysicalCF}):
\begin{equation}
 \mathcal A_L=4\bigl[\operatorname{Tr}C-\|C\|_F^2-\|F\|_F^2\bigr],
 \qquad \|C\|_F^2=\sum_{i,j}|C_{ij}|^2.
 \label{sn:AFnumerical}
\end{equation}
We checked $C=C^\dagger$ and $F=-F^{\mathsf T}$ before symmetrizing
the numerical matrices. This contraction has no sampling error;
its accuracy depends on the DMRG state. We monitored changes in
energy and AF over the final sweeps, as well as the final bond dimension.

For $g=0.125,0.25,0.375,0.5,0.625$ in main Fig.~1,
we used $L=100,200,\ldots,1000$, seven sweeps, truncation cutoff
$10^{-11}$ and maximum allowed bond dimension $32768$.
The final bond dimensions were only $10$--$38$.
At stronger coupling the required bond dimension and number of sweeps
increased, and the smallest size included in the fit varied.
For example, the $g=0.95$ fit in main Fig.~1 uses
$L=600,700,800,900,1000$, ten sweeps, cutoff $10^{-12}$,
and final bond dimension $245$. The changes in AF between the
last sweeps were $1.2\times10^{-10}$--$4.9\times10^{-9}$.
Although these runs did not pass the code's strict internal stability
test, these small changes and the excellent agreement with the analytical
slope support retaining the data.
Main Fig.~2 uses $L_{\min}=200$, the smallest size included in
the fit, at every displayed coupling. At $g=0.95$ this also includes
$L=200,300,400$, giving $m_{\rm fit}=0.271111$ rather than
$0.271170$ in main Fig.~1. Both fits agree closely with the analytical
result. Their difference measures sensitivity to the finite-size fitting
window, rather than statistical sampling uncertainty.

For the $t$--$V$ model we fixed $N=L/2$, so $F=0$.
The baseline runs used ten sweeps, cutoff $10^{-11}$ and maximum
allowed bond dimension $8192$. Below the transition $g=1/2$,
the plotted slopes use $L=100,200,300$. At $g=1/2$ we excluded
the $L=300$ record because its AF changed by $2.32$ in the last
sweep. The fit uses $L=100,200,400$ and gives a slope $0.2073$.

\paragraph{Exact contraction of the MRE (main Fig.~3b).}
After obtaining the ground state in the even-parity sector, we form
its two-copy amplitudes with all sites of copy~1 before those of
copy~2. The unitary in main-text Eq.~(\mref{eq:mre-definition})
is a product of commuting rotations, each acting on the two modes
$c_{j,1},c_{j,2}$ at the same physical site $j$. We apply these
rotations successively, retaining their fermionic signs in the chosen
mode ordering. The resulting amplitude matrix $\Phi_{xy}$ has only
even--even and odd--odd parity blocks, denoted $X_0,X_1$.
The purity and MRE are then
\begin{equation}
 p_L=\sum_{a=0,1}\|X_aX_a^\dagger\|_F^2,
 \qquad M_2=-\log p_L.
 \label{sn:exactpurity}
\end{equation}
The main panel uses $L=16,18$, $g=0.3,0.4$ and
$\zeta=j\pi/24$, $j=1,\ldots,6$.
For the inset we computed $L=10,12,14,16,18$ at
$g=0.5,0.8$ and $\zeta=0.02,0.04,0.06,0.08,0.12$ radians;
the figure displays $L=10,18$.
Across the 74 size--coupling--angle combinations, the largest
eigenvector residual $\|H\psi-E\psi\|$ was
$7.6\times10^{-13}$ in units of $t$, and
$|\sum_a\|X_a\|_F^2-1|<1.4\times10^{-15}$.

\section{Matrix product state sampling of the replica purity}
\label{sn:sampling}

We use the direct sampling method and bounded purity estimator of
Ref.~\cite{Matsuda2026Sampling}. We give the conventions and
implementation details needed for the present calculations, without
repeating the general derivation of that method.
The target is the purity $p_L$ in main-text
Eq.~(\mref{eq:mre-definition}), for the rotated state
$|\Phi_g\rangle=U(\zeta)|\psi_g\rangle^{\otimes2}$.
In its amplitudes $\Phi_{xy}=\langle x,y|\Phi_g\rangle$,
$x,y$ are complete occupation strings; all copy-1 modes precede
all copy-2 modes, and sites within either copy run from left to right.

\paragraph{Sampling the rotated state.}
The normalized DMRG state is represented as a matrix product state
(MPS), with amplitudes
$\psi(n_1,\ldots,n_L)=M_1^{n_1}\cdots M_L^{n_L}$.
At site $j$, $M_j^0,M_j^1$ are matrices of size
$\chi_{j-1}\times\chi_j$, with $\chi_0=\chi_L=1$.
We put them in right-canonical form,
$\sum_{n=0,1}M_j^n(M_j^n)^\dagger=I_{\chi_{j-1}}$,
and keep them fixed throughout sampling.
An output pair $z_j=(x_j,y_j)$ specifies the two replica occupations
at site $j$. The local rotation $R$ fixes $|00\rangle,|11\rangle$
and acts as
\begin{align}
 |10\rangle&\mapsto \cos\zeta\,|10\rangle+\sin\zeta\,|01\rangle,
 \nonumber\\
 |01\rangle&\mapsto \cos\zeta\,|01\rangle-\sin\zeta\,|10\rangle.
 \label{sn:localrotation}
\end{align}

We select the pairs $z_j$ successively using their conditional Born
probabilities. After selecting sites $1,\ldots,j-1$, the partial
amplitudes are stored in two $\chi_{j-1}\times\chi_{j-1}$ matrices
$B_p$, separated by the parity $p=0,1$ of the earlier \emph{input}
occupations in copy~2. Their two indices are the open MPS bond
indices of the two copies. The matrices include the local rotations
and fermionic signs, and are divided by the square root of the
probability of the selected output pairs. Initially $B_0=(1)$ and
$B_1=(0)$. For each candidate $z=(x_j,y_j)$ compute
\begin{align}
 T_{z,p'}&=\sum_{\substack{p,u,v=0,1\\p\oplus v=p'}}
 (-1)^{up}R_{z,uv}(M_j^u)^{\mathsf T}B_pM_j^v,
 \nonumber\\
 w_z&=\|T_{z,0}\|_F^2+\|T_{z,1}\|_F^2 .
 \label{sn:sampleupdate}
\end{align}
Here $u,v$ are input occupations at site $j$,
$R_{z,uv}=\langle z|R|uv\rangle$, and $\oplus$ is addition
modulo two. The transpose is not a Hermitian conjugate because this
is a ket-amplitude contraction. The sign $(-1)^{up}$ moves the
copy-1 input mode past the earlier copy-2 modes.
Right-canonical normalization contracts the unmeasured sites;
fixed input parity makes the two remaining parity sectors orthogonal.
Thus $w_z$ are conditional probabilities with $\sum_z w_z=1$.
Draw $z_j$ from these four probabilities and set
$B_{p'}=T_{z_j,p'}/\sqrt{w_{z_j}}$.
After site $L$, the grouped-copy amplitude is
\begin{equation}
 \Phi_{xy}=(-1)^{\sum_{i<j}y_i x_j}
 B_0\prod_{j=1}^L\sqrt{w_{z_j}} .
 \label{sn:sampleamplitude}
\end{equation}
Only $B_0$ remains because each input chain has even parity.
The final sign restores the grouped-copy ordering and must be
retained in products of amplitudes. Prescribed amplitudes are
evaluated by the same recursion with the output pairs fixed; a
zero conditional weight gives zero amplitude.

\paragraph{Purity estimator and statistical analysis.}
Draw $(x,y)$ and $(x',y')$ independently from $|\Phi_{xy}|^2$,
then evaluate the crossed amplitudes $\Phi_{xy'}$ and $\Phi_{x'y}$.
Writing $A=\Phi_{xy}\Phi_{x'y'}$ and
$B=\Phi_{xy'}\Phi_{x'y}$, the bounded estimator is
\begin{equation}
 h=\frac{2\operatorname{Re}(A^*B)}{|A|^2+|B|^2},
 \qquad |h|\leq1 .
 \label{sn:boundedestimator}
\end{equation}
Set $h=0$ if the denominator vanishes. The joint sampling probability
is $|A|^2$. Interchanging $y,y'$ leaves $h$ invariant, so
$\mathbb E[h]=\tfrac12\sum_{x,x',y,y'}(|A|^2+|B|^2)h=p_L$,
using the purity expression in main-text
Eq.~(\mref{eq:mre-purity-start}). We average $h$ over independent
pairs and take $-\log\widehat p_L$ only after averaging, with
$\widehat p_L>0$.

Main Fig.~3(a) uses $L=60,80,100,120$ at
$g=0.925,0.95,0.975,0.9875,0.99375,1$,
with $\zeta=\pi/4$, $t=\Delta=1$ and no pinning field.
For run $j$, let $N_j$ denote the number of independent pairs,
$\widehat p_j$ their mean estimator, and $e_j$ its standard error.
Independent runs are pooled before taking the logarithm:
\begin{equation}
 \widehat p_L=\frac{\sum_jN_j\widehat p_j}{\sum_jN_j},
 \qquad
 \sigma_L^2=\sum_j\left(\frac{N_j}{\sum_kN_k}\right)^2e_j^2.
 \label{sn:poolpurity}
\end{equation}
Repeated records from the same random stream contribute only once.
For each coupling we fit $M_2(L)\simeq mL+b$ by minimizing
\begin{equation}
 \chi^2(m,b)=\sum_L
 \frac{[\widehat p_L-\exp(-mL-b)]^2}{\sigma_L^2},
 \qquad m\geq0 .
 \label{sn:purityfit}
\end{equation}
The reported slope errors describe sampling uncertainty for the
prepared states and this fit form; they do not include DMRG errors
or corrections to the assumed size dependence.
At $g=1$, independent repeats use a DMRG truncation cutoff of
about $10^{-12}$ instead of $10^{-11}$.
At small angles, main-text Eq.~(\mref{eq:mre-af-curvature}) gives
$1-p_L=\mathcal A_L\zeta^2+O_L(\zeta^4)$.
An error small relative to $p_L$ need not resolve this small
difference; main Fig.~3(b) therefore uses the exact contraction
described in Sec.~\ref{sn:num}.

\end{document}